# A reference-guided dose prediction method modeling trade-off variation: proof-of-concept study in prostate volumetric-modulated arc therapy

Lin Ma[1,†], Huan Amanda Liu[1], Pragalv Karki[1], Andrew Foong[1], Mingli Chen[2], and Weiguo Lu[2,†]

[1] Department of Radiation Oncology, Mayo Clinic, 200 1st St SW, Rochester, MN 55905, USA

[2] Medical Artificial Intelligence and Automation Laboratory, Department of Radiation Oncology, University of Texas Southwestern Medical Center, 2280 Inwood Rd, Dallas, TX 75390, USA

[†] Corresponding authors

## Abstract

**Background:** Reference-guided dose-volume histogram (DVH) prediction has been reported in the literature to model trade-off variation using historical plans. This class of method could be useful for physicians to explore trade-offs before dosimetry planning and potentially reduce back-and-forth plan revisions. Extending this concept to spatial dose distributions requires training a deep learning model to learn trade-off information from anatomy and dose images.

**Purpose:** To develop DeepTuning as an extension from DVH to spatial dose distributions, and investigate feature learning from reference plans, dependence on position and anatomy, guidance to new patients, and prediction accuracy.

**Methods:** A prior encoder processes contours to provide anatomical features and a population-average trade-off representation. A posterior encoder processes contours and dose to extract a dose-specific representation. Their difference defines a trade-off feature displacement derived from reference plan. The feature displacement is added to a new patient’s prior representation to guide the prediction. The two-dimensional (2D) implementation was trained and evaluated using 99 prostate volumetric-modulated arc therapy (VMAT) cases, each with two plans differing in rectum sparing (pro-conformal and pro-sparing trade-off types). Feature displacements from one reference case guided direct predictions under two nominal trade-off types for patients in the test set. Posterior reconstruction on the same patient evaluated feature accuracy; direct application to new patients tested trade-off changes; surface fitting to ground truth (GT) measured prediction accuracy; and reference-patch translations tested dependence on absolute position.

**Results:** Posterior reconstruction achieved cohort-mean 2mm/2% gamma passing rates (GPRs) of 96.8% and 96.1% for pro-conformal and pro-sparing doses. Direct application of the corresponding trade-off feature displacements produced mean in-field rectum doses of 43.5 and 34.6 Gy, respectively, reflecting the desired trade-off directions. In the separate surface-fitting evaluation, 2mm/2% GPRs showed absolute increases of 5.3% and 7.6% over the population-average baseline. Mean absolute errors in mean rectum dose decreased from 2.4 to 1.6 Gy and from 4.2 to 1.3 Gy for two trade-off types (one-sided $p = 0.0008$ and $p = 3 \times 10^{-8}$).

**Conclusions:** DeepTuning learned useful trade-off information from spatial dose examples and guided the trade-off predictions for new patients in a prostate VMAT dataset. Absolute-position dependence was suppressed but not eliminated. Relative anatomical dependence is expected. Its effect on prediction accuracy remains the principal question for future studies.

## Symbols

| | |
|---|---|
| $X$ | Anatomy structures represented by multi-channel binary masks. Each channel is processed as a $192 \times 192 \times 1$ axial patch during model training and inference. |
| $Y$ | Ground truth radiation dose distribution |
| $\hat{Y}$ | Predicted dose distribution |
| $\mathbb{E}$ | Encoder. $\mathbb{E}_p$ denotes the prior encoder. $\mathbb{E}_q$ denotes the posterior encoder |
| $\mathbb{D}$ | Shared decoder. |
| $\boldsymbol{G}$ | Shallow feature maps that store multiscale geometry information |
| $\boldsymbol{M}$ | Deep $1024 \times 6 \times 6 \times 1$ feature maps used to calculate the mean vector $\mu$ of the trade-off encoding. |
| $\boldsymbol{\Sigma}$ | Deep $1024 \times 6 \times 6 \times 1$ feature maps used to calculate the standard deviation vector $\sigma$ of the trade-off encoding. |
| $\boldsymbol{Z}$ | Deep $1024 \times 6 \times 6 \times 1$ feature maps that store spatial trade-off-related activations before vectorization. |
| $\mu$ | Vector of means of the latent Gaussian distribution that trade-off feature $\mathcal{z}$ follows |
| $\sigma$ | Vector of standard deviations of the latent Gaussian distribution that trade-off feature $\mathcal{z}$ follows |
| $\mathcal{z}$ | Vectorized trade-off encoding feature sampled from $\mathcal{N}(\mu, \sigma^2)$ with size $2048 \times 1 \times 1 \times 1$. $\mathcal{z} = \mu$ during inference. $\mathcal{z}_p$ represents the population-average trade-off, and $\mathcal{z}_q$ represents a dose-specific trade-off. |
| $\Delta\mathcal{z}$ | Trade-off displacement feature vector, defined as $\Delta\mathcal{z} = \mathcal{z}_q - \mathcal{z}_p$. It represents the displacement from the population-average trade-off to a specific trade-off. |
| $\mathcal{g}$ | Hand-crafted geometry features used for matching query and reference slices |
| $\boldsymbol{P}$ | Position encoding map for trade-off features |

# 1 Introduction

DeepTuning extends the reference-guided trade-off prediction approach introduced for dose-volume histograms (DVHs) by Zhang et al[1] to spatial dose distributions. This proof-of-concept study examines how a neural network can extract trade-off information from reference dose distributions and use it to guide dose predictions for new patients.

Active treatment planning time and the wall-clock elapsed time from contour ready to plan approval are two different concepts. Modern treatment planning systems (TPSs) can complete one iteration of optimization within minutes to hours, whereas clinical workflow studies report wall-clock elapsed planning time of several days. For example, reported active TPS operation time for intensity-modulated radiation therapy (IMRT) and volumetric modulated arc therapy (VMAT) averaged 165 minutes in a Japanese survey conducted in 2022[2], for dynamic modulated arc therapy (DMAT) around few minutes in 2026[3]. In contrast, workflow studies reported median elapsed planning time of 96-120 hours[4] and a mean of 3.2 days[5] using the task completion time stamps in the record and verify system. These observations motivate the effort to improve planning workflow rather than speeding up optimization alone.

Treatment planning requires negotiation among competing objectives, including target dose uniformity, dose falloff, and sparing of organs at risk (OARs). In the conventional workflow, a physician reviews a plan, approves it or requests an adjustment (eg: trade one objective for another), and returns it to the dosimetrist for refinement. The plan can spend much of the elapsed time idle in the chart, waiting for physician review or dosimetrist action rather than undergoing active review or reoptimization because their schedules are not aligned. Each additional review and revision can repeat this waiting cycle. Experienced dosimetrists may anticipate physician preferences or make multiple candidate plans, and physicians may communicate detailed constraints and trade-off selection upfront, but both depend on experience and effective communication. Predicting several spatial dose distributions before sending the planning task to dosimetrists could provide a more concrete basis for discussing trade-offs and communicating planning intent. If the resulting optimized plan meets that intent at its first review and is approved, subsequent revision and waiting cycles could be spared. This motivates an artificial intelligence (AI) tool to predict dose distributions with various trade-offs to support upfront trade-off exploration.

Knowledge-based planning (KBP) predicts patient-specific dose information from anatomy. Early machine learning methods predicted DVHs[6–8] and were validated across multiple disease sites[9–12]. Deep learning subsequently enabled spatial dose prediction[13–15]. KBP has improved planning quality, consistency, and efficiency[16,17]. However, a fixed population-average prediction does not provide upfront exploration of different trade-offs. Evidence that conventional KBP routinely reduces review and revision cycles remains limited.

A small body of work has explored machine learning for trade-off prediction and physician-facing upfront exploration. An example OAR objective is: $w \times [f(d) - f^{goal}]_+^2$, where $f$ defines function form, $w$ is the weight or priority assigned, $f(d)$ is the objective value evaluated for current dose $d$, and $f^{goal}$ is the desired goal value. The positive difference $[f(d) - f^{goal}]_+$ is the objective overshoot. These trade-off prediction approaches fall in three categories by their input: optimization-weight conditioning methods expect $w$ as input, planning-goal conditioning methods use $f^{goal}$ as input, and reference-guided methods do not require a specific parameter set as input. Instead, it needs examples of reference plans with previously achieved trade-offs as input. They are detailed below:

- **Optimization-weight conditioning.** For prostate fixed-gantry IMRT, Nguyen et al[18] used weighted voxel-wise squared dose deviations as the objective function with prescription dose as goal value for the planning target volume (PTV) and zero Gy as goal value for bladder, rectum, femoral heads, and body. The PTV weight was fixed at 1 while OAR weights varied between 0 and 1. Users can control OAR weights which were encoded in avoidance masks in the model input. For prostate VMAT, Jensen[19] used PTV homogeneity (D2%-D98%) and bladder and rectum D25% as objective functions, while goal values were homogeneity below 10% and D25% below 30%. Input structure masks were scaled by priorities (how Eclipse TPS names weight) supplied by users. These inputs provide direct priority control, but their effect depends on the objective function definitions and objective goal values used during training. The flexibility to change objectives definitions and goals or adapt a pretrained model to institutional plans with different settings requires further investigation.
- **Planning-goal conditioning.** Prostate fixed-gantry IMRT models have used anatomy and desired DVHs as inputs[20,21]. A more recent approach for head-and-neck VMAT and IMRT used desired OAR mean doses and target homogeneity as user controls[22]. Dose-valued inputs are clinically interpretable. However, there was a lack of mechanism to constrain users from jointly improving competing objectives. The reliability of predictions in response to infeasible input goals requires further evaluation.

- **Reference-guided prediction.** A complementary approach derives trade-off information from historical dose examples[1]. For head-and-neck IMRT DVH prediction, they selected for each query case 35 geometrically similar patients from a large database, which formed a “case reference set” (CRS). A query-case-specific KBP model was trained by the CRS, and then was used to predict DVHs for the query case and the reference cases in the CRS. Differences between clinical and predicted DVH representations in the CRS were analyzed to derive case-specific trade-off directions, which were applied to the query case’s baseline prediction. This produces an à la carte selection of DVH predictions without requiring optimization weights or requested dose goals. However, the output remains in DVH space, and a separate KBP model is needed for each query case.

Within this reference-guided category, DeepTuning investigates an extension from DVH variation to spatial dose patterns. A neural network learns trade-off representations from reference plans. Reference-derived feature displacements are then used to guide dose prediction for a new patient. The central issue is whether the learned representation preserves trade-off information in the reference plan and enables accurate trade-off-guided prediction for new patients. We propose four questions for this new research direction:

- **Q1.** Given a reference dose distribution, can a neural network learn a latent representation containing trade-off information? How can the accuracy of the extracted features be evaluated?
- **Q2.** Does the representation depend on (a) absolute patient position within the image and (b) relative patient geometry (structure volumes, spatial relationships between PTV and OARs, etc)?
- **Q3.** Can reference-derived features alter the trade-off of dose predictions for new patients? How can prediction accuracy be measured?
- **Q4.** How do dependencies on (a) absolute position and (b) relative patient geometry affect trade-off-guided predictions for new patients?

Section 2 describes the design principles, model, data, and inference pipelines. Section 3 reports training behavior, dose prediction with population-average trade-off, trade-off feature extraction and analysis, and trade-off-guided prediction results. Section 4 answers Q1-Q4 using the design rationale and experimental findings and summarizes limitations and future directions. Supplementary material provides additional results. Supplementary video accompanying Figure 9 directly visualizes the mechanism of this method.

# 2 Materials and Methods

## 2.1 Big picture

Dose distributions depend on both anatomy and the selected trade-off among competing objectives. The target determines the location of the high-dose region, while OARs influence dose falloff and the spatial redistribution (carving) of dose. Thus, the same contours can correspond to different dose distributions. DeepTuning models this one-to-many mapping by combining geometry information with a selected trade-off representation. The rationale for representing trade-off patterns in the deepest features of a U-Net and learning them through an encoder with convolutional neural network structure is detailed in supplementary Section S2.1. The main framework follows three working principles.

First, contours alone cannot specify a dose-specific trade-off. The prior encoder $\mathbb{E}_p$ processes structure masks $X$ to provide multiscale geometry features $\boldsymbol{G}$ and a contour-conditioned population-average trade-off representation $z_p$.

Second, contours together with dose contain information about the achieved trade-off. The posterior encoder $\mathbb{E}_q$ processes $X$ and the reference dose $Y$ to extract a dose-specific representation $z_q$.

Third, the shared decoder $\mathbb{D}$ combines $\boldsymbol{G}$ with a selected trade-off representation $z$. Using $z_p$ gives a population-average prediction; using $z_q$ reconstructs the reference dose; applying a reference-derived displacement to the $z_p$ of a new patient gives a trade-off-guided prediction for the new patient. Section 2.2 defines the model components, and Sections 2.4 and 2.5 describe their use during training and inference.

## 2.2 Model architecture

The current implementation processes two-dimensional (2D) axial slices. The framework could be extended to two-and-a-half-dimensional (2.5D) or three-dimensional (3D) architectures, but those extensions were not evaluated here. The prior encoder $\mathbb{E}_p$, posterior encoder $\mathbb{E}_q$, and shared decoder $\mathbb{D}$ are described below.

The prior encoder $\mathbb{E}_p$ (Figure 1) receives six binary structure-mask channels $X$: PTV, bladder, rectum, left femoral head, right femoral head, and body. Each channel is a $192 \times 192 \times 1$ axial patch covering $48\text{ cm} \times 48\text{ cm}$ physical area. An initial $3 \times 3$ convolution produces $32 \times 192 \times 192 \times 1$ features, followed by five convolution and down-sampling levels to produce $1024 \times 6 \times 6 \times 1$ features. Each level uses a ResNet block[23] with group normalization[24], as shown in Figure 2. Outputs from the five non-deepest levels, ranging from $32 \times 192 \times 192 \times 1$ to $512 \times 12 \times 12 \times 1$, form $\boldsymbol{G}$ and pass to the decoder through skip connections.

After the fifth down-sampling layer, the $1024 \times 6 \times 6 \times 1$ feature map is routed to three $1 \times 1$ convolutional layers, producing three $1024 \times 6 \times 6 \times 1$ feature maps. The first two products $\boldsymbol{M}_p$ and $\log \boldsymbol{\Sigma}_p$ are then processed to obtain the distribution parameters $\mu_p$ and $\log \sigma_p$ for vectorized trade-off representation $z_p$ Because vectorization removes the spatial information from trade-off features, the decoder requires spatial guidance to place the learned trade-off pattern at appropriate locations on patient anatomy. The third branch therefore generates an anatomy-conditioned position encoding map $\boldsymbol{P}$, which determines where the vectorized trade-off signals are restored on the $6 \times 6$ deep feature grid. The three branches are processed as follows.

- $\boldsymbol{M}_p$ is passed to a customized layer (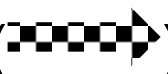) consisting of Top-$K$ average pooling[25–27], Bottom-$K$ average pooling, and channel-wise concatenation. Top-$K$ and Bottom-$K$ average pooling provide a middle ground between global max/min pooling and global average pooling. For each channel, the largest and smallest $K$ values in the $6 \times 6$ feature map are identified separately, and the average of each set is calculated. Global max/min pooling is a special case of this operation when $K = 1$.

Compared with global max/min pooling, this operation is more numerically stable; compared with global average pooling, it better preserves salient features. The resulting two $1024 \times 1 \times 1 \times 1$ feature maps are concatenated along the channel dimension to form a $2048 \times 1 \times 1 \times 1$, or 2048-length, vector $\mu_p$. We set $K = 8$ to reduce sensitivity to activation splitting under input translation. The feature-map analysis motivating this choice is presented in supplementary material Section S2.2 and supplementary Figure S4.

- $\log \boldsymbol{\Sigma}_p$ is passed to a retrieval operation (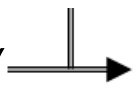). For each channel of $\boldsymbol{M}_p$, the locations of the maximum and minimum values are identified, yielding 2048 locations in total. Values are then retrieved from $\log \boldsymbol{\Sigma}_p$ at the same locations to form the 2048-length vector $\log \sigma_p$.
- The third $1024 \times 6 \times 6 \times 1$ feature map is passed to a customized layer (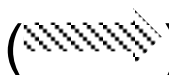), consisting of parallel softmax and softmin operations. The resulting two $1024 \times 6 \times 6 \times 1$ probability maps are concatenated along the channel dimension to form the position encoding map $\boldsymbol{P}$, with size $2048 \times 6 \times 6 \times 1$.

Using the prior encoder outputs $\left(\boldsymbol{G}, \mu_p, \log \sigma_p, \boldsymbol{P}\right)$, $z_p$ can be sampled from a 2048-dimensional diagonal Gaussian distribution with mean $\mu_p$ and standard deviation $\sigma_p = \exp(\log \sigma_p)$. During inference, random sampling is disabled and $z_p$ is set directly to $\mu_p$. The prior encoder operation is given by Eqn (1)

$$\boldsymbol{G}, z_p, \boldsymbol{P} = \mathbb{E}_p(X) \qquad \text{Eqn (1)}$$

The posterior encoder $\mathbb{E}_q$ ($q$ for *posterior*) has seven input channels: the six structure channels and the dose distribution normalized to the prescription dose. The posterior encoder has the same backbone architecture as the prior encoder, except for this additional dose input channel. After the fifth down-sampling layer, the $1024 \times 6 \times 6 \times 1$ feature map is routed to two $1 \times 1$ convolutional layers, producing two $1024 \times 6 \times 6 \times 1$ feature maps, $\boldsymbol{M}_q$ and $\log \boldsymbol{\Sigma}_q$, as labeled in Figure 1. The vectors $\mu_q$ and $\log \sigma_q$ are then calculated using the same operations as in the prior encoder, namely Top/Bottom-$K$ average pooling and retrieval from the locations of the maximum and minimum values. Unlike the prior encoder, the posterior encoder does not generate a position encoding map, and its non-deepest feature maps are not used.

From the posterior encoder outputs $\left(\mu_q, \log \sigma_q\right)$, $z_q$ is sampled from $\mathcal{N}(\mu_q, \sigma_q^2)$ during training and assigned deterministically to $\mu_q$ during inference. During training, $z_q$ is optimized to encode the trade-off features embedded in the input dose distribution. The posterior encoder operation is given by Eqn (2)

$$\sim, z_q = \mathbb{E}_q(X, Y) \qquad \text{Eqn (2)}$$

The shared decoder receives $\boldsymbol{G}$ and the position encoding map $\boldsymbol{P}$ from the prior encoder, together with a selected vector $z$. During training and posterior inference, this vector is $z_q$ (Figure 1). Broadcasting the product of $K$, $\boldsymbol{P}$, and $z$ produces a $2048 \times 6 \times 6 \times 1$ feature map. The map $\boldsymbol{P}$ restores spatial placement, while $K$ compensates for the magnitude reduction from Top/Bottom-$K$ averaging. Supplementary Section S2.3 explains this restoration operation. The decoder is defined by Eqn (3).

$$\hat{Y} = \mathbb{D}(\boldsymbol{G}, K \times \boldsymbol{P} \times z) \qquad \text{Eqn (3)}$$

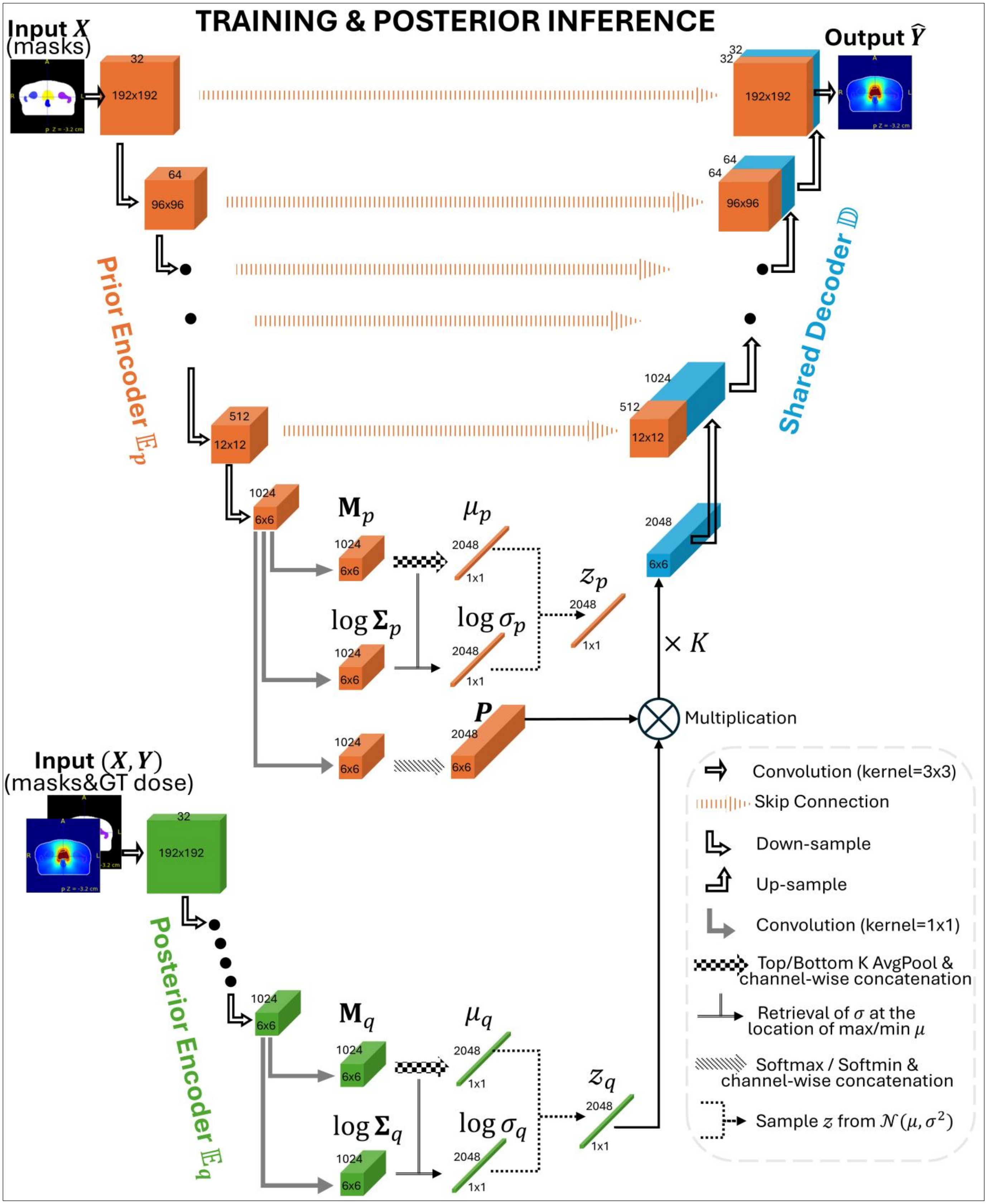

Figure 1. Model training and posterior inference pipeline. Feature maps are represented by blocks in colors while mathematical operations are represented by arrows. Please refer to Section 2.2 for complete information. The dimension and number of channels are marked on the feature maps. Abbreviations: ground truth (GT), average pooling (AvgPool), maximum (max), and minimum (min).

The restored map is repeatedly upsampled and concatenated with $\boldsymbol{G}$ through skip connections. The output $\hat{Y}$ has dimensions $1 \times 192 \times 192 \times 1$, matching the input patch spatially. A final rectified linear unit (ReLU) enforces dose nonnegativity. The output is a fraction of prescription dose and is converted to Gy by multiplying by the prescription dose.

One $192 \times 192$ patch ($48\text{ cm} \times 48\text{ cm}$) was used when it contained the entire body on an axial slice. Otherwise, three or nine overlapping patches covered the body, with overlap maximized so the tile just covered it. Predictions were merged and zero-padded to the computed tomography (CT) image dimensions. In overlapping regions, weights were $w_A = d_A/(d_A + d_B)$ and $w_B = 1 - w_A$, where $d_A$ and $d_B$ are the pixel’s distances to the boundaries of patches A and B. This distance-weighted blending preserved $C^0$ continuity.

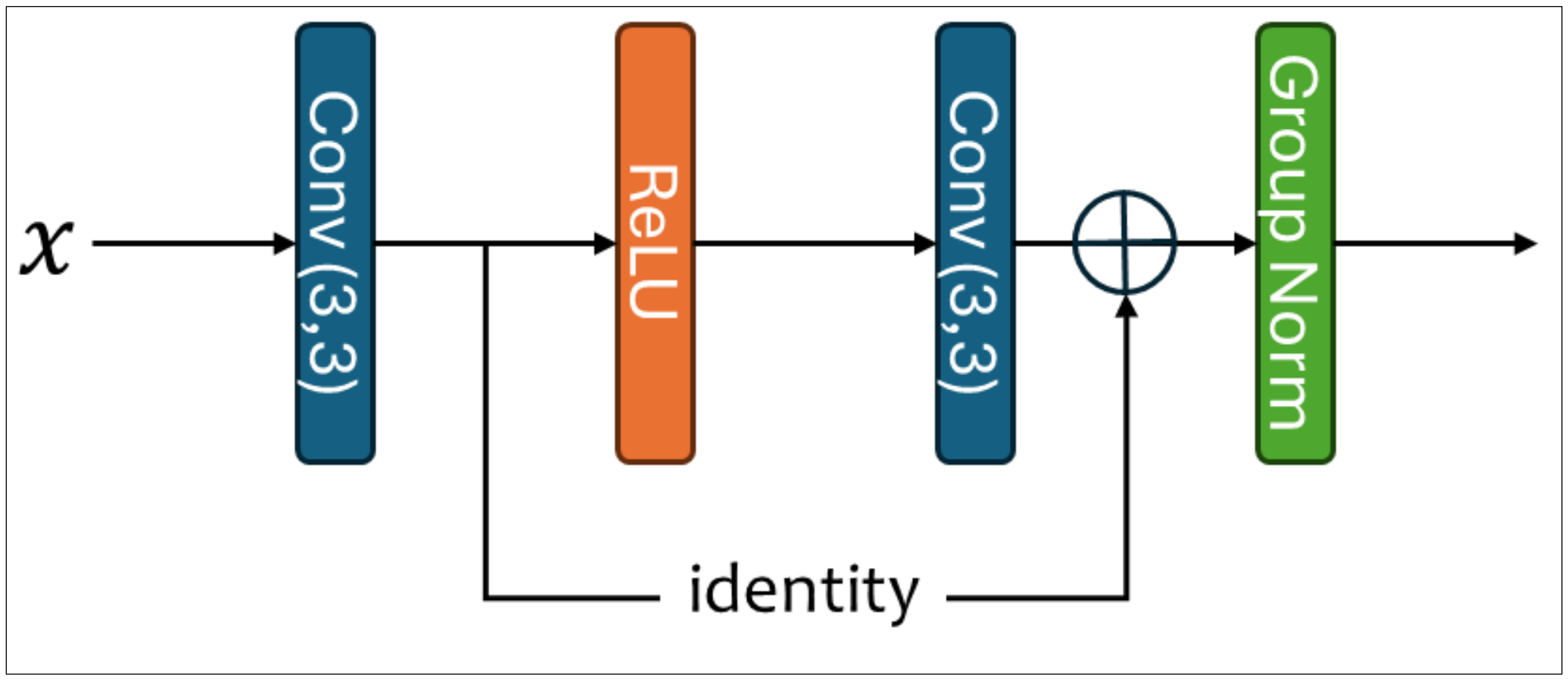

Figure 2. Network structure within each level of the prior encoder and posterior encoder. Input feature map $x$ has dimensions of 32(channels)x192(width)x192(height)x1(thickness), 64x96x96x1, 128x48x48x1, 256x24x24x1, 512x12x12x1 at the beginning of each level. After the group normalization (GroupNorm) layer, the output feature map has the same size as the input. It is then fed to a down-sample layer (not plotted here) to the next level with the number of channels doubled and each spatial dimension halved. Outputs from all five levels in the prior encoder form geometry information $\boldsymbol{G}$. Other abbreviations: convolution (Conv) and rectified linear unit (ReLU).

## 2.3 Experimental data

The dataset comprised 99 anonymized prostate cases with approval from institutional review board. Two plans were retrospectively optimized, forming 198 plans total. Structures included the PTV, bladder, rectum, femoral heads, and body. The PTV was the intact prostate or prostate plus seminal vesicles expanded by 5 mm. The prescription was 70 Gy in 35 fractions. Two full-arc VMAT plans per case were generated in a research TPS[28] with two trade-off labels. The “pro-conformal” label describes a dose pattern without dominant carving around a particular OAR, whereas “pro-sparing” describes greater dose carving around the rectum. These labels describe dose carving, not an improvement in target conformity index. Both plans used a hard 70 Gy lower objective and a 73.5 Gy upper objective for the PTV, and 0 Gy upper objectives for OARs. Objectives and weights were identical except for an increased weight for rectum objective in the pro-sparing plan.

Across all 99 patients, the pro-conformal and pro-sparing plans had mean rectum doses of 43.4 ± 6.0 Gy and 37.5 ± 7.2 Gy, respectively, in the in-field region (axial slices containing PTV). PTV D95 remained comparable at 99.9 ± 0.02% and 99.9 ± 0.1% (mean ± standard deviation). Target coverage is consistent in both types of plans, while the angular modulation differs. The spatial dose distributions reflect greater contribution from lateral beams and reduced contribution from anterior and posterior beams in pro-sparing plans, which carve dose around rectum better. For each case, the two plans formed a paired set of dose distributions with the same anatomy but different trade-offs. All structure sets and dose distributions were resampled to an isotropic resolution of 2.5 mm for model training and inference.

## 2.4 Model training

The model was trained using the prostate VMAT dataset described in Section 2.3. The 99 patients were randomly divided into a training set ($n = 58$), validation set ($n = 10$), and test set ($n = 31$). No patient had an anterior-posterior separation greater than 48 cm. Three patients in test set had a left-right separation greater than 48 cm.

Algorithm 1: Model training and posterior inference

For each epoch, iterate over patients in the training dataset

1. Randomly pick a plan (pro-conformal or pro-sparing)
2. Randomly select an in-field axial slice. Crop 1 patch centered on PTV and $B - 1$ patches in random locations from this axial slice. Assemble the structures and doses in the $B$ patches as batch data $X$ and $Y$
3. Input $X$ to prior encoder and forward propagate. Derive geometry information $\boldsymbol{G}$, population-average trade-off representation $z_p$, and position encoding map $\boldsymbol{P}$
   $$\boldsymbol{G}, z_p, \boldsymbol{P} = \mathbb{E}_p(X)$$
4. Input $X$ and dose $Y$ to posterior encoder and forward propagate. Extract trade-off $z_q$ from input dose
   $$\sim, z_q = \mathbb{E}_q(X, Y)$$
5. Input geometry info $\boldsymbol{G}$, position encoding map $\boldsymbol{P}$, and the trade-off info $z_q$ to decoder and forward propagate. Predict dose $\hat{Y}$
   $$\hat{Y} = \mathbb{D}(\boldsymbol{G}, K \times \boldsymbol{P} \times z_q)$$
6. Calculate loss functions defined in Eqn (4)
7. Backward propagate and update the weights of all networks ($\mathbb{E}_p$, $\mathbb{E}_q$ and $\mathbb{D}$)

Training followed Figure 1 and Algorithm 1. Each epoch iterated over all training patients. For each patient, one plan and one in-field axial slice containing the PTV were randomly selected. A batch contained $B$ patches of size $192 \times 192 \times 1$ from that slice: one centered on the PTV and the others translated randomly within $[-10\text{ cm}, +10\text{ cm}]$ in each direction, without truncating the body. Thus, each batch presented the same anatomy-dose relationship at different absolute positions on the image. The posterior encoder supplied sampled $z_q$, and the prior encoder supplied $\boldsymbol{G}$ and $\boldsymbol{P}$, to the shared decoder. All three components were trained jointly by minimizing the loss function defined in Eqn (4).

$$\boldsymbol{\mathcal{L}} = \mathcal{L}_2(\hat{Y}, Y) + \lambda_{KL} \cdot KL\left(z_q \,||\, z_p\right) + \lambda_{TI} \cdot \sum_{i,j \in B} \mathcal{L}_2(\mu_q^i, \mu_q^j) \qquad \text{Eqn (4)}$$

- The first term is the dose reconstruction loss, defined as the $L_2$ loss or mean squared error between input and predicted dose. It addresses Q1: when the same contours are paired with different doses, the contour-only pathway cannot identify which dose was supplied. Accurate reconstruction therefore requires the posterior representation to preserve information distinguishing the dose-specific trade-offs. The same loss also trains the geometry features needed to reconstruct input dose.

- The second term is the Kullback-Leibler (KL) divergence between the posterior and prior latent Gaussian distributions, $\mathcal{N}(\mu_q, \sigma_q^2)$ and $\mathcal{N}(\mu_p, \sigma_p^2)$. Eqn (5) gives the per-channel contribution, averaged across 2048 channels. The direction $KL(z_q \parallel z_p)$ encourages mode covering[29]: a broader prior distribution covers the distinct posterior representations needed to reconstruct different trade-offs. Its mean $\mu_p$ provides the population-average representation, while $\sigma_p$ models variation among training plans.

$$KL(z_q \parallel z_p) = log\frac{\sigma_p}{\sigma_q} + \frac{\sigma_q^2 + (\mu_q - \mu_p)^2}{2\sigma_p^2} - \frac{1}{2} \qquad \text{Eqn (5)}$$

- The third term addresses Q2 about dependence on absolute position. Translating contours and dose together within patch window preserves their anatomical relationships and trade-off pattern, so the vectorized representation should remain unchanged if encoding trade-off information is intended. Another useful analogy is that trade-off interpretation from a human plan evaluation is independent of where patient CT and dose are positioned on the TPS user interface window. Convolutional networks are not inherently translation invariant because of effects including aliasing and boundaries[30]. We therefore used an $L_2$ loss between posterior means $\mu_q$ from patches with random translations in the same batch. This loss and Top/Bottom-$K$ pooling together encourage translational invariance in feature space.

The models were trained for 200 epochs using the Adam optimizer, and the epoch with the best validation loss was selected for model evaluation. The initial learning rate was set to $10^{-4}$, reduced to $5 \times 10^{-5}$ after epoch 50, and further reduced to $10^{-5}$ after epoch 150. The batch size $B$ was 6. The loss weights were $\lambda_{KL} = 10^{-4}$ for the KL loss and $\lambda_{TI} = 10^{-2}$ for the translational invariance loss.

## 2.5 Model inference

Four inference pipelines separate reconstruction, baseline prediction, feature extraction, and trade-off-guided prediction. Posterior inference evaluates the accuracy of learned features (Q1); prior inference provides the population-average baseline; reference feature extraction calculates trade-off feature displacements; and injecting displacement to the prior inference addresses trade-off-guided prediction (Q3).

### *2.5.1 Posterior inference*

The data routing in posterior inference is identical to that during training (Figure 1 and Algorithm 1 steps 3-5) but sets $z_q$ deterministically to $\mu_q$ rather than sampling.

For Q1, reconstruction accuracy in dose space provides a practical measure of the trade-off information preserved by the extracted features, without requiring a pre-defined ground truth (GT) trade-off feature. This pipeline requires doses from historical patients which serve as both model input and GT. It is not designed for prospectively predicting doses for new patients from contours alone. Contours and doses of both trade-off types from test-set patients are used to evaluate whether the learned feature representations can reconstruct corresponding doses. Results are reported in Section 3.2.1.

### 2.5.2 Prior inference

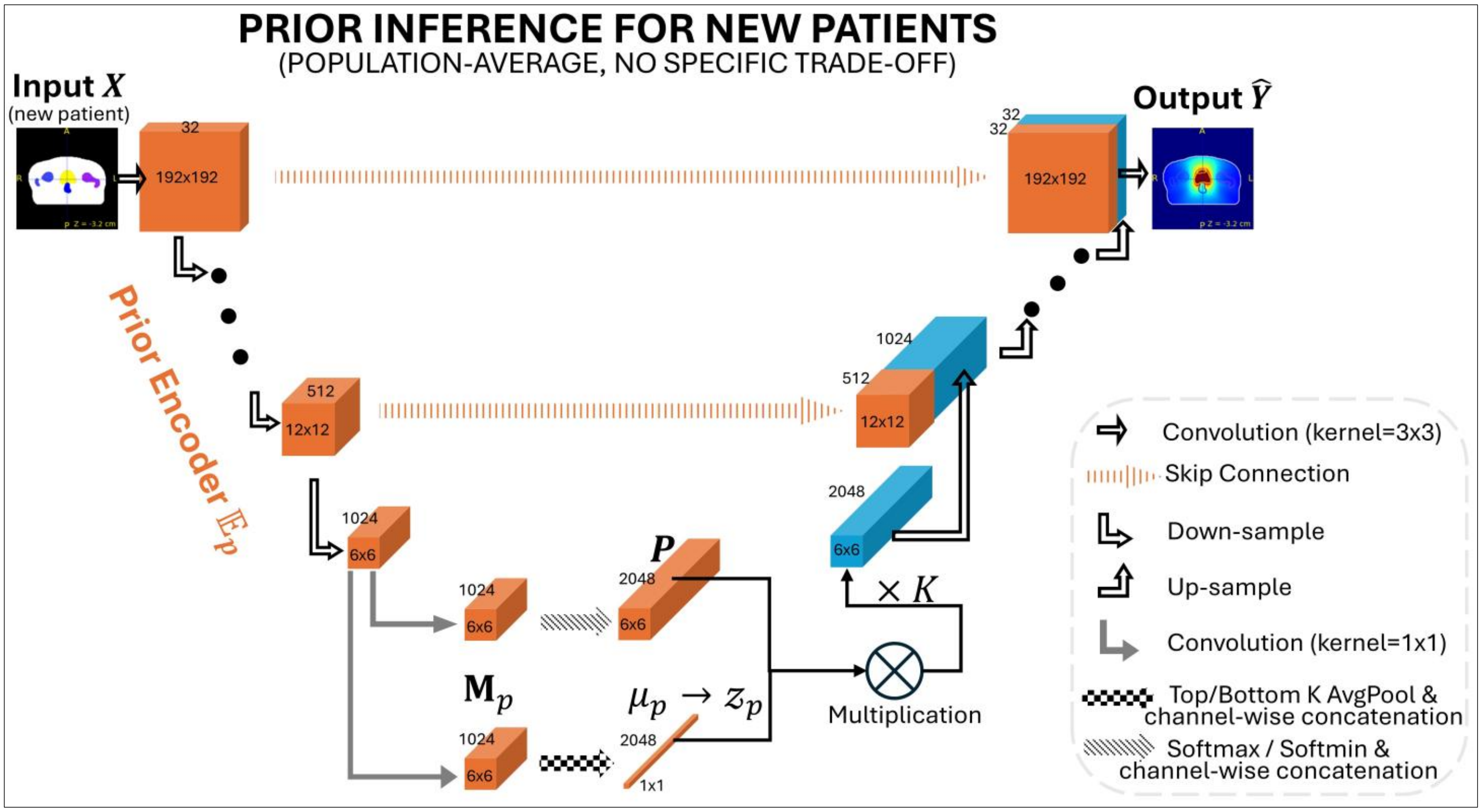

Figure 3. Prior inference pipeline that predicts population-average dose for new patients without specific trade-off. Abbreviation: average pooling (AvgPool).

Prior inference connects $\mathbb{E}_p$ to $\mathbb{D}$ without the posterior encoder (Figure 3). Contours alone provide $\boldsymbol{G}$, $\boldsymbol{P}$, and the population-average representation $z_p$, set deterministically to $\mu_p$ during inference. Because of the KL divergence loss in the feature space, $z_p$ intends to represent population-average trade-off and so does the prediction result in dose space.

Algorithm 2: Prior inference pipeline (population-average, no trade-off)

**Input:** Structure set $X$ of the test case

**Output:** Volumetric dose prediction

**Steps:** For each in-field axial slice

1. Crop one or multiple patches to cover the entire body structure. Assemble the structures in those patches as batch data $X$
2. Input $X$ to prior encoder and forward propagate. Derive geometry information $\boldsymbol{G}$, population-average trade-off encoding vector $z_p$, and position encoding map $\boldsymbol{P}$

   $$\boldsymbol{G}, z_p, \boldsymbol{P} = \mathbb{E}_p(X)$$

3. Input the results from the previous step to decoder and forward propagate. Predict dose $\hat{Y}$

   $$\hat{Y} = \mathbb{D}(\boldsymbol{G}, K \times \boldsymbol{P} \times z_p)$$

4. Merge the patch dose predictions to one axial slice

   Concatenate all slice dose predictions to an in-field volume and output

Algorithm 2 describes the detailed process. This pipeline provides a population-average baseline, against which trade-off-guided predictions are compared later. Results are reported in Section 3.2.2.

### *2.5.3 Trade-off extraction*

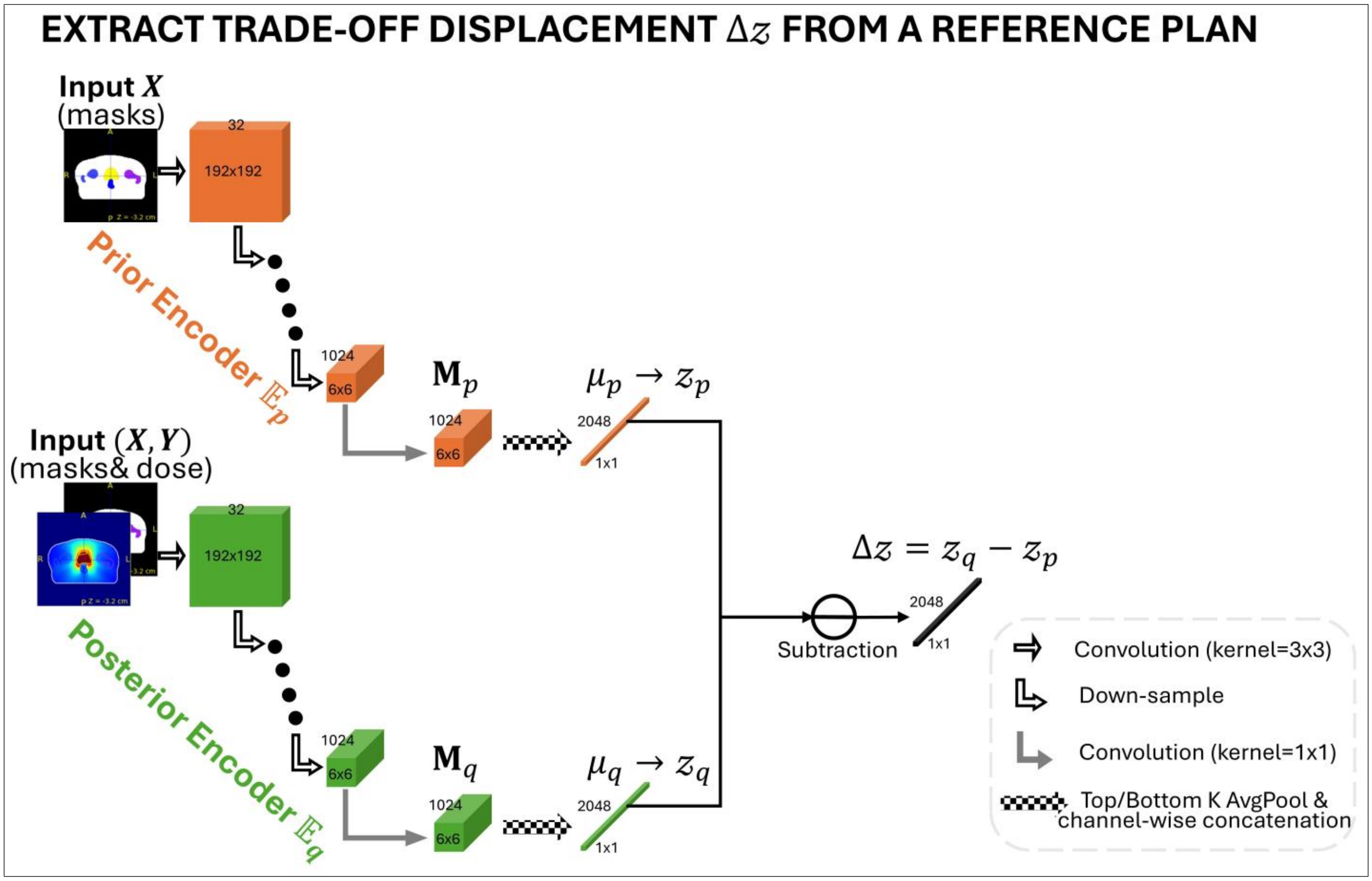

Figure 4. Extract dose-specific trade-off information from historical plan. Inputs are structures and doses with trade-offs. Output is dose-specific trade-off feature or trade-off displacement vector $\Delta z$. Please find details in Section 2.5.3 and Algorithm 3. Abbreviation: average pooling (AvgPool).

Reference features are extracted offline from historical plans using both encoders, without the decoder (Figure 4 and Algorithm 3). Contours provide the population-average representation $z_p$, and each paired dose provides a dose-specific representation $z_q$. Their difference, $\Delta z$, is the trade-off feature displacement. When predicting doses for new patients, DeepTuning applies $\Delta z$, rather than the entire $z_q$, and adds it to the new patient’s own $z_p$. Feature analysis is reported in Section 3.2.3; dependence on absolute position (Q2) and its effect on dose (Q4) are examined in Discussion.

The other half of Q2 is the dependence on relative patient geometry. During reference trade-off extraction, both $z_p$ and $z_q$ depend on the input contours (reference geometry); subtraction is not assumed to remove that dependence from $\Delta z$. This is expected because trade-off is first determined by the presence of OARs and then their spatial relationships. Two axial slices with different sets of OAR form different trade-off problems. The dependence is not a limitation of model design, but an expected behavior of reference guidance methods established in the prior work[1]. The geometry similarity used for reference selection was based on distance-to-target histograms in that work[1]. In this proof-of-concept study for spatial dose prediction, we started from a measure based on volume and presence. Each reference slice is indexed by a simple geometry descriptor $\mathcal{g}$: a dictionary of axial-slice structure volumes. Algorithm 3 stores this descriptor with the slice’s trade-off displacements. The learned $\Delta z$ carries trade-off information; $\mathcal{g}$ is only a retrieval key for selecting a geometrically similar slice.

Algorithm 3: Extract trade-offs from a reference case

**Input:** Reference case, composed of one structure set $X$ and multiple doses $\{Y^i\}$ with different trade-offs. $i$ indexes trade-offs

**Output:** Pairs of hand-crafted geometry feature and trade-off displacements calculated from in-field slices: $\left(\mathcal{g}, \{\Delta z^i\}\right)^j$, where $j$ indexes which pair

**Steps:** For each in-field axial slice

1. Calculate hand-crafted geometry feature $\mathcal{g}$
2. Crop a patch centered on PTV. Assemble the structures and doses in this patch as $X$ and $\{Y^i\}$
3. Input $X$ to prior encoder $\mathbb{E}_p$ and forward propagate. Derive population-average trade-off encoding vector $z_p$

   $$\sim, z_p, \sim = \mathbb{E}_p(X)$$

4. For each reference dose $Y^i$
   a. Calculate the trade-off $z_q^i$ by posterior encoder $\mathbb{E}_q$

   $$\sim, z_q^i = \mathbb{E}_q(X, Y^i)$$

   b. Calculate trade-off displacement vector for trade-off $i$ by

   $$\Delta z^i = z_q^i - z_p$$

5. Store the pair of (geometry feature $\mathcal{g}$ and trade-off feature displacements $\{\Delta z^i\}$) for this slice

### 2.5.4 *Prior inference with trade-offs*

Prior inference with trade-offs predicts multiple spatial dose distributions for a new patient using contours and stored reference displacements (Figure 5 and Algorithm 4). Reference features are retrieved automatically by geometry matching.

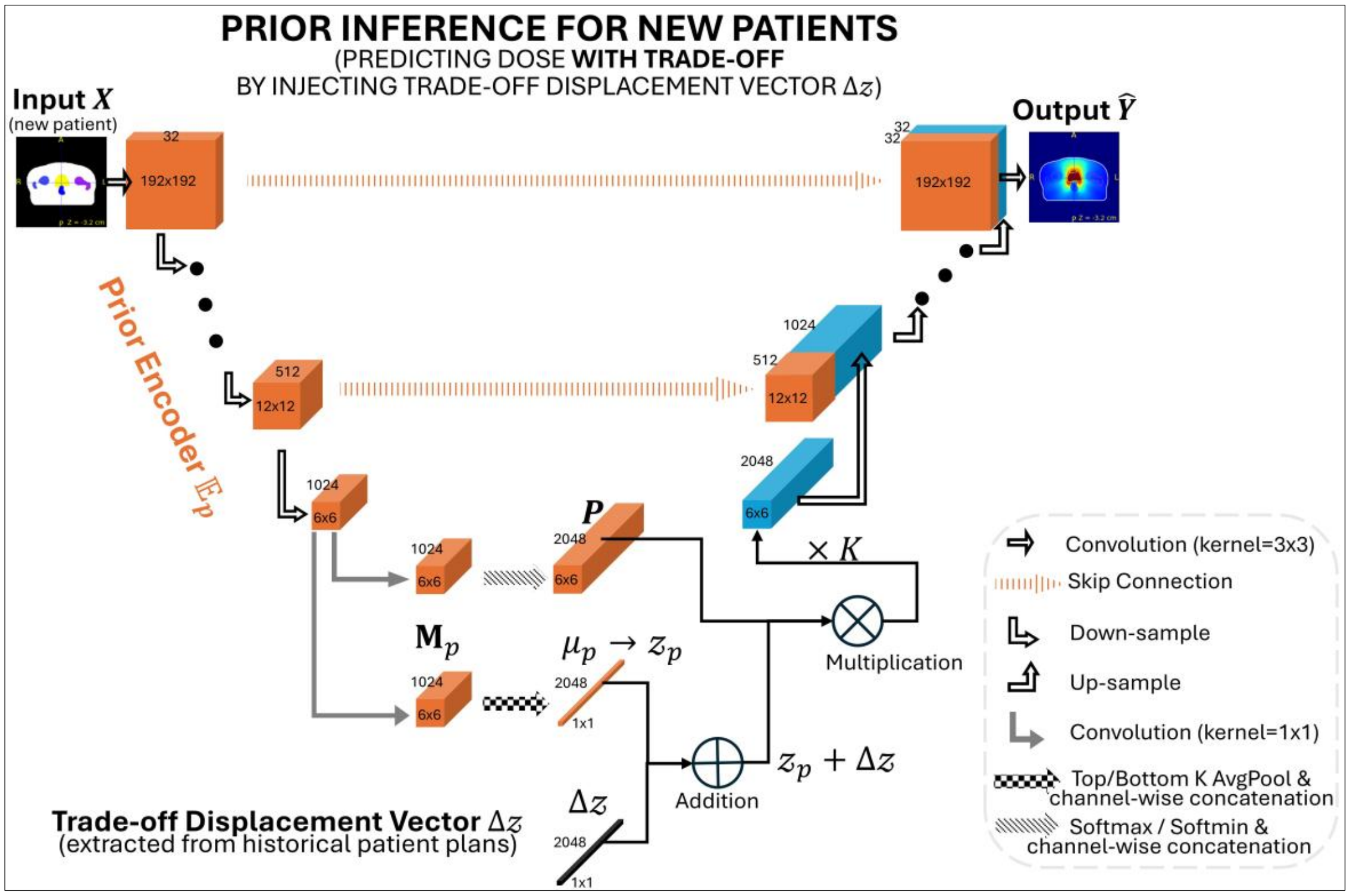

Figure 5. Prior inference pipeline that predicts dose guided by reference trade-off for new patients

For a query slice, the process to identify a matching slice from references is detailed below. First, the same set of OARs must be present on both query and reference: a match is rejected if any OAR is present in only one of them. Second, eligible reference slices are ranked by the volume-similarity score $\sum_k w_k \left(1-\frac{|V_k-V_k'|}{V_k+V_k'}\right)$, where $w_k$ is the weight for structure $k$, and $V_k$ and $V_k'$ are its query and reference slice volumes. The sum is evaluated over structures present in the matched slices. Weights were 1 for PTV, bladder, and rectum; 0.1 for each femoral head; and 0 for body. After patch preparation as described in the last paragraph of Section 2.2, the prior encoder supplies the query slice’s $\boldsymbol{G}$, $\boldsymbol{P}$, and $\mathcal{z}_p$. The selected reference displacement is added as $\mathcal{z} = \mathcal{z}_p + \Delta\mathcal{z}$, and the decoder predicts the corresponding dose. Patch predictions are merged into slices and assembled into an in-field volume.

We call these outputs *direct trade-off-guided predictions*: an à la carte selection of dose distributions reflecting reference-derived trade-offs. The population-average prediction is subsequently included as the baseline. They are compared with the baseline to determine whether changing the reference feature displacements produces a meaningful trade-off on new patients in Section 3.2.4.1, addressing the first part of Q3.

---

Algorithm 4: Prior inference pipeline with trade-off guidance in the *single reference setting*

---

**Input:** Structure set $X$ of the test case, pairs of hand-crafted geometry feature and trade-off features $\left(\mathcal{g}, \{\Delta\mathcal{z}^i\}\right)^j$ calculated from the reference case. ($i$ indexes trade-off and $j$ indexes pair)

**Output:** Volumetric dose predictions for test cases with multiple trade-offs

**Steps:** For each in-field axial slice

1. Among reference slices with the same OAR set, calculate geometry feature $\mathcal{g}$ for the test case and find the best matching $\mathcal{g}^j$ from the reference case based on similarity score. Retrieve the trade-off features $\{\Delta\mathcal{z}^i\}$ from the $j$th $(\mathcal{g}, \{\Delta\mathcal{z}^i\})$ pair
2. Crop one or multiple patches to cover the entire body structure. Assemble the structures in those patches as batch data $X$
3. Input $X$ to prior encoder and forward propagate. Derive geometry information $\boldsymbol{G}$, population-average trade-off feature $\mathcal{z}_p$, and position encoding map $\boldsymbol{P}$

   $$\boldsymbol{G}, \mathcal{z}_p, \boldsymbol{P} = \mathbb{E}_p(X)$$

4. For each trade-off feature $\Delta\mathcal{z}^i$ from $\{\Delta\mathcal{z}^i\}$
   a. Apply trade-off feature by $\mathcal{z}^i = \mathcal{z}_p + \Delta\mathcal{z}^i$
   b. Input the results from the previous step to decoder and forward propagate. Predict dose $\hat{Y}^i$ with trade-off $i$

   $$\hat{Y}^i = \mathbb{D}(\boldsymbol{G}, K \times \boldsymbol{P} \times \mathcal{z}^i)$$

   c. Merge the patch dose predictions to one axial slice

   Concatenate all slice dose predictions to an in-field volume for all types of trade-offs

---

This proof-of-concept study employs a *single reference setting*, in which each slice of the test patient is matched to one slice from one reference patient (selected in Section 3.2.3). In this setting, the slice-level predictions could be assembled into dose volumes by reference trade-off types. This is a restricted case of the intended *broad reference setting* in Section 4, in which a query slice may find match from multiple reference patients each with varying numbers of trade-off types. The number and type of available trade-off-guided dose predictions may vary by slice and need not form a fixed set of corresponding dose volumes.

To measure prediction accuracy for the second part of Q3, we used an *interpolation-based surface fitting*. Weighted interpolation of the direct predictions defines a predicted Pareto-like surface, $\sum_i w_{i,s}\hat{Y}_s^{\,i}$, with $\sum_i w_{i,s} = 1$ and $w_{i,s} \geq 0$ ($i$ is trade-off index, $s$ is slice index). The term does not assert Pareto optimality. Here, Eqn (6) identifies the closest interpolated prediction $\hat{Y}$ to a given GT dose by constrained least squares, solved with sequential least squares programming (SLSQP) in SciPy. Fitting weights were optimized independently for each axial slice, and fitted slices were assembled into a dose volume for analysis. Gamma analysis and DVH comparison with GT then measure prediction accuracy (Section 3.2.4.2) for the second part of Q3. This slice-wise fitting is compatible with the broad reference setting, in which a fixed set of corresponding dose volumes is not assumed. A single shared set of weights across the full volume would impose an additional restriction that is not inherent to the slice-level predictions. This interpolation-based method was supported by prior work on measuring distance between two Pareto surfaces[31].

$$\min_{\{w_{i,s}\}} \left( \left\| Y_s^{GT} - \sum_i w_{i,s}\hat{Y}_s^{\,i} \right\|_2^2 \right), \quad \textit{s.t.} \sum_i w_{i,s} = 1 \text{ and } w_{i,s} \geq 0 \qquad \text{Eqn (6)}$$

## 2.6 Manuscript preparation

ChatGPT (OpenAI; GPT-3.5, GPT-4o, and GPT-5.6) was used to discuss methodological concepts, assist with code review and debugging, and support manuscript organization and language editing. Authors proposed the original method, designed the experiments, and verified AI output. No patient data or protected health information were entered into the tool.

# 3 Results

## 3.1 Training process

| (a) Dose reconstruction loss | (b) KL Divergence loss |
| --- | --- |
| 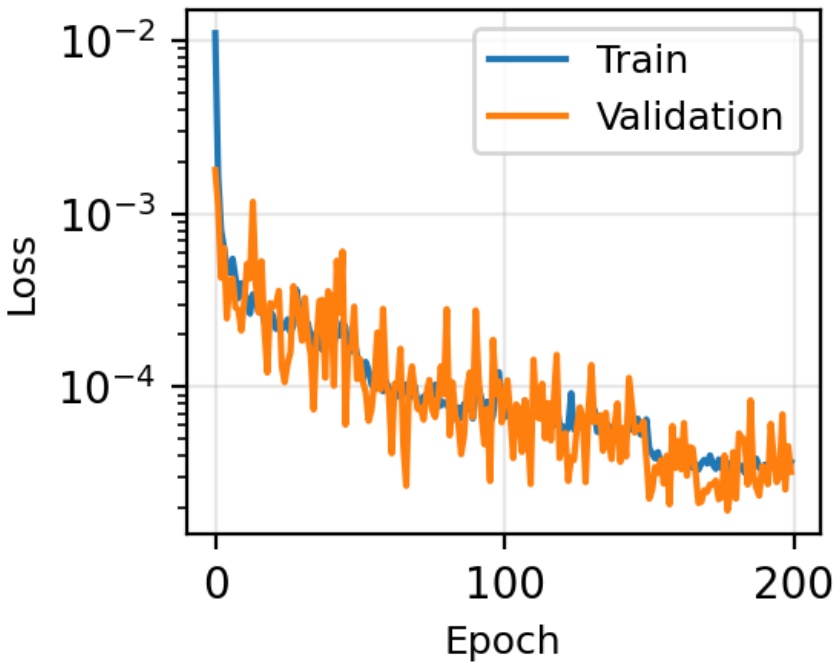 | 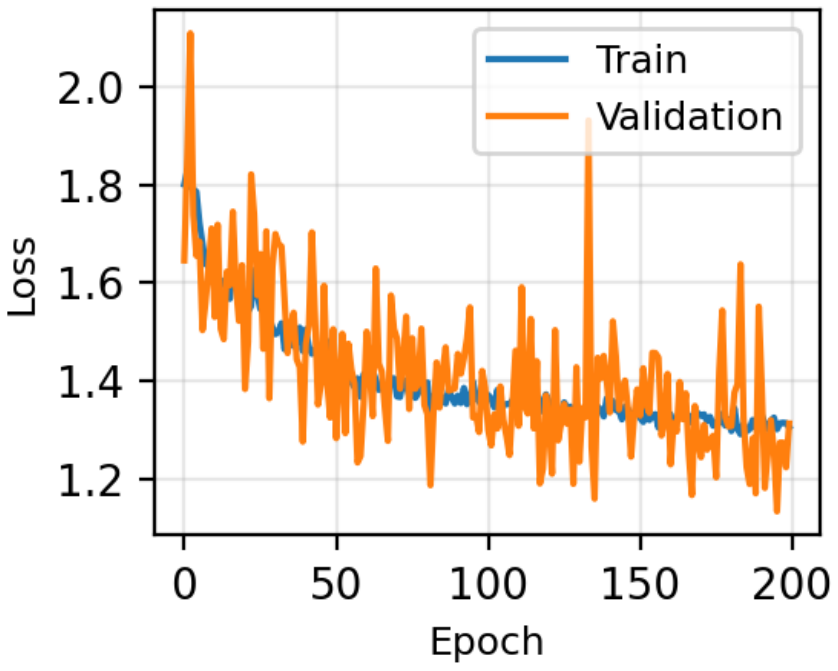 |
| (c) Translational Invariance loss for $z_q$ | (d) Translational Invariance loss for $\Delta z$ |
| 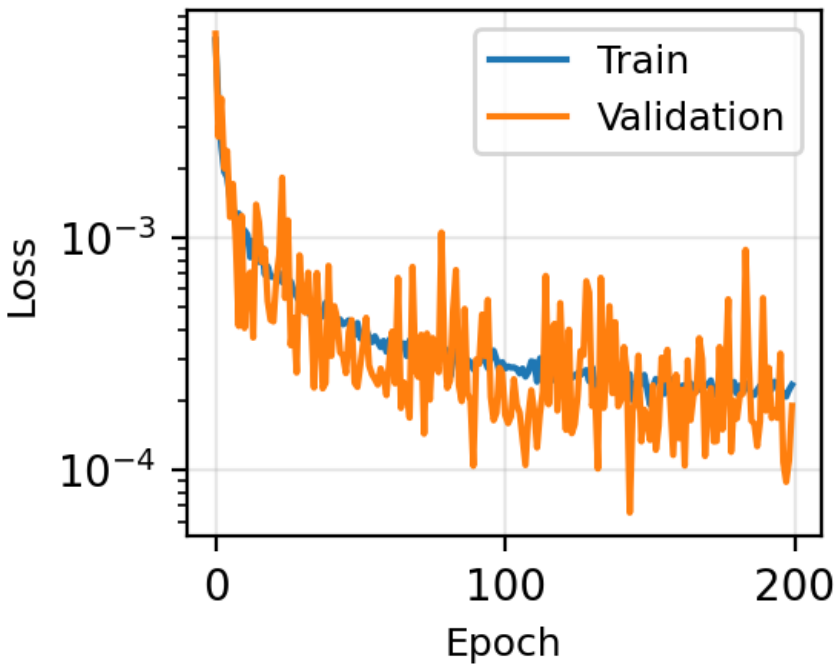 | 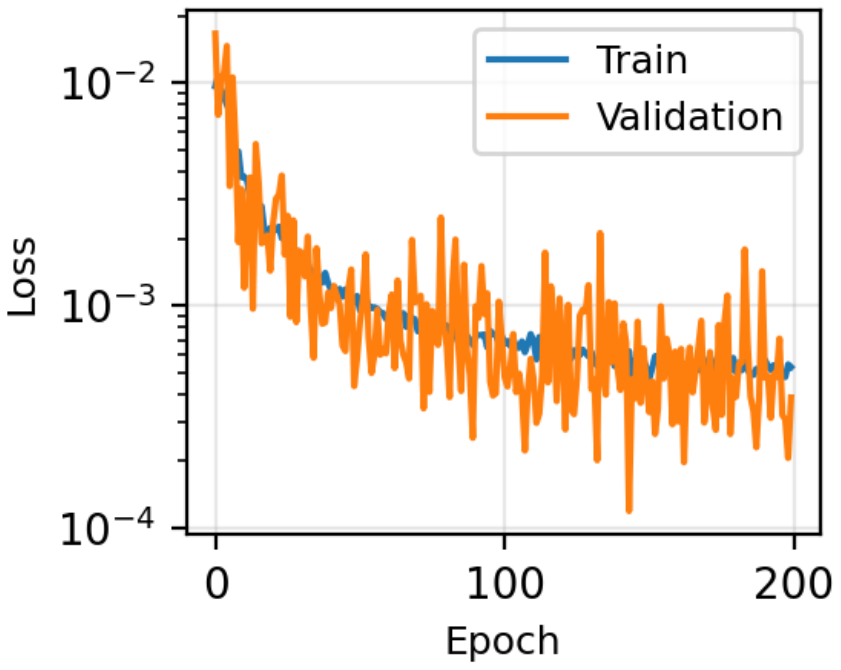 |

Figure 6. Training and validation loss curves. Abbreviation: Kullback-Leibler (KL) divergence.

The training process described in Section 2.4 was performed on a Windows 11 workstation with an NVIDIA RTX 5000 graphics processing unit (GPU). The algorithm was implemented in PyTorch 1.12 with CUDA 11.6. Training for 200 epochs took approximately six hours. The model from the epoch with the lowest validation loss ($171^{st}$ epoch) was selected as the final model for evaluation. The prior encoder, posterior encoder, and decoder contained 15.7, 14.7, and 17.7 million trainable parameters, respectively. The corresponding computational costs for one forward pass were 13.3, 13.3, and 12.7 billion floating-point operations (GFLOPs).

Figure 6 shows the unsmoothed training and validation losses. Dose reconstruction loss decreased to approximately $4 \times 10^{-5}$. With the nonzero-dose body region occupying approximately 50% of the patch, this corresponds to a root mean squared difference of about 1% of prescription. KL divergence remained nonzero, consistent with a prior distribution covering distinct posterior trade-off representations. The translational-invariance results are interpreted in the answer to Q2 in Discussion.

## 3.2 Model inference

Sections 3.2.1 and 3.2.2 report posterior inference and the population-average baseline. Section 3.2.3 analyzes the extracted features and selects a reference case. Section 3.2.4 reports direct trade-off-guided predictions and prediction accuracy measured by surface fitting.

Dose predictions for the 31 test patients were generated for axial slices containing the PTV and assembled into an in-field volume. All dose comparisons, including gamma analysis, DVHs, and PTV and OAR dose metrics, were restricted to this in-field region. Spatial dose agreement with GT was evaluated using global gamma passing rates (GPRs) at 2mm/2% and 3mm/3% criteria in the region where GT dose is greater than 10% of prescription. PTV coverage was assessed using D95 expressed as a percentage of the prescription dose. PTV homogeneity was defined as $1 - \frac{D2-D98}{D50}$ and reported as a percentage, with higher values indicating greater homogeneity. OAR metrics included the mean dose and D2cc for the rectum and bladder. Results are reported as mean ± standard deviation across patients. For each dose metric, the mean absolute error (MAE) was calculated from the patient-wise absolute differences between prediction and GT.

### *3.2.1 Posterior inference*

Posterior inference reconstructed the paired pro-conformal and pro-sparing doses of the 31 test patients (Table 1). Their GT mean rectum doses were 43.1 and 37.8 Gy, respectively; reconstruction preserved this distinction, with predicted means of 42.4 and 39.1 Gy and MAEs of 0.9 and 1.4 Gy. Mean bladder dose MAE was 0.6 Gy for both plan types. Cohort-mean GPRs were 96.8% and 96.1% at 2 mm/2%, and 99.4% and 99.0% at 3 mm/3%. Predicted PTV D95 values were 99.9% and 99.4%, with MAEs of 0.4% and 0.7%. Table 1 also reports PTV homogeneity and OAR D2cc. For the representative test case in Figure 7, posterior inference reproduced both the rectum-carving pattern of the pro-sparing dose and the pro-conformal spatial distribution. The rectum DVHs followed their respective GT curves despite an approximately 15 Gy separation between the two GT plans. These results address Q1 by showing reconstruction of doses with distinct trade-offs on unseen patients.

(a) GT dose, posterior inference prediction and their difference for pro-conformal trade-off

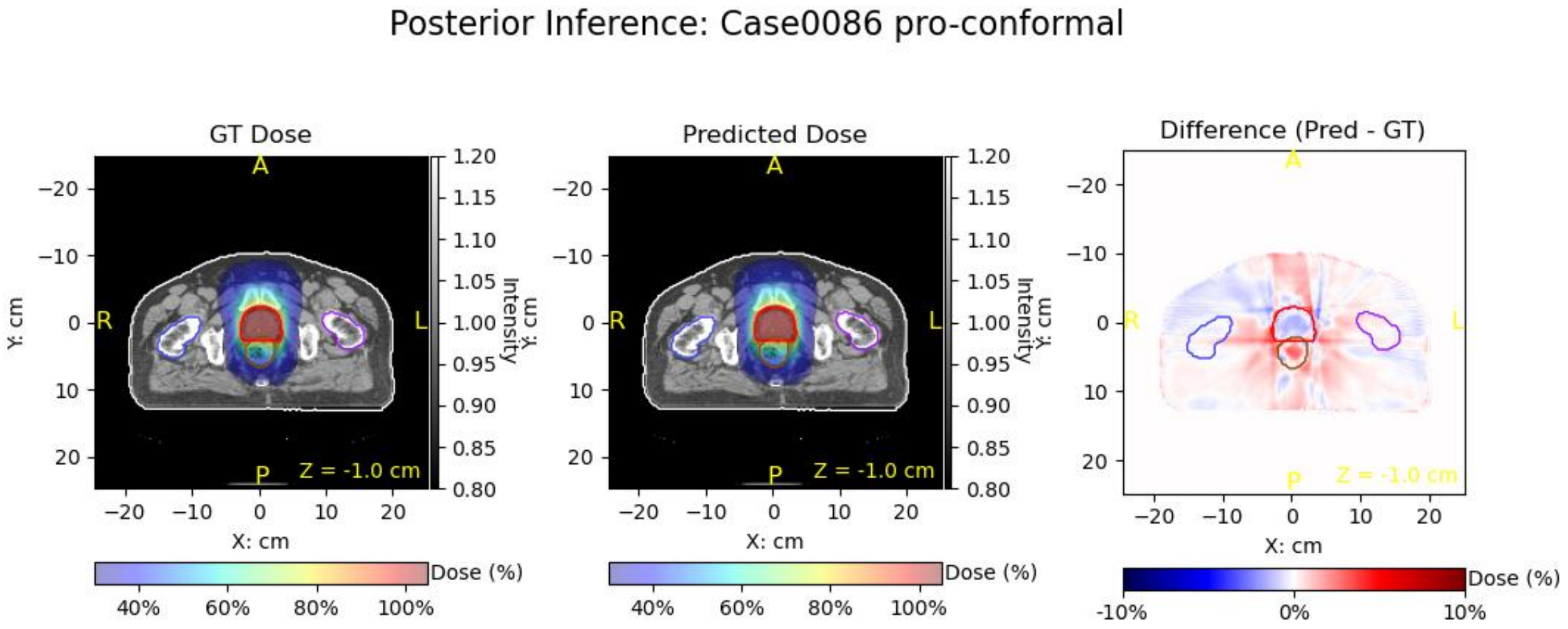

(b) GT dose, posterior inference prediction and their difference for pro-sparing trade-off

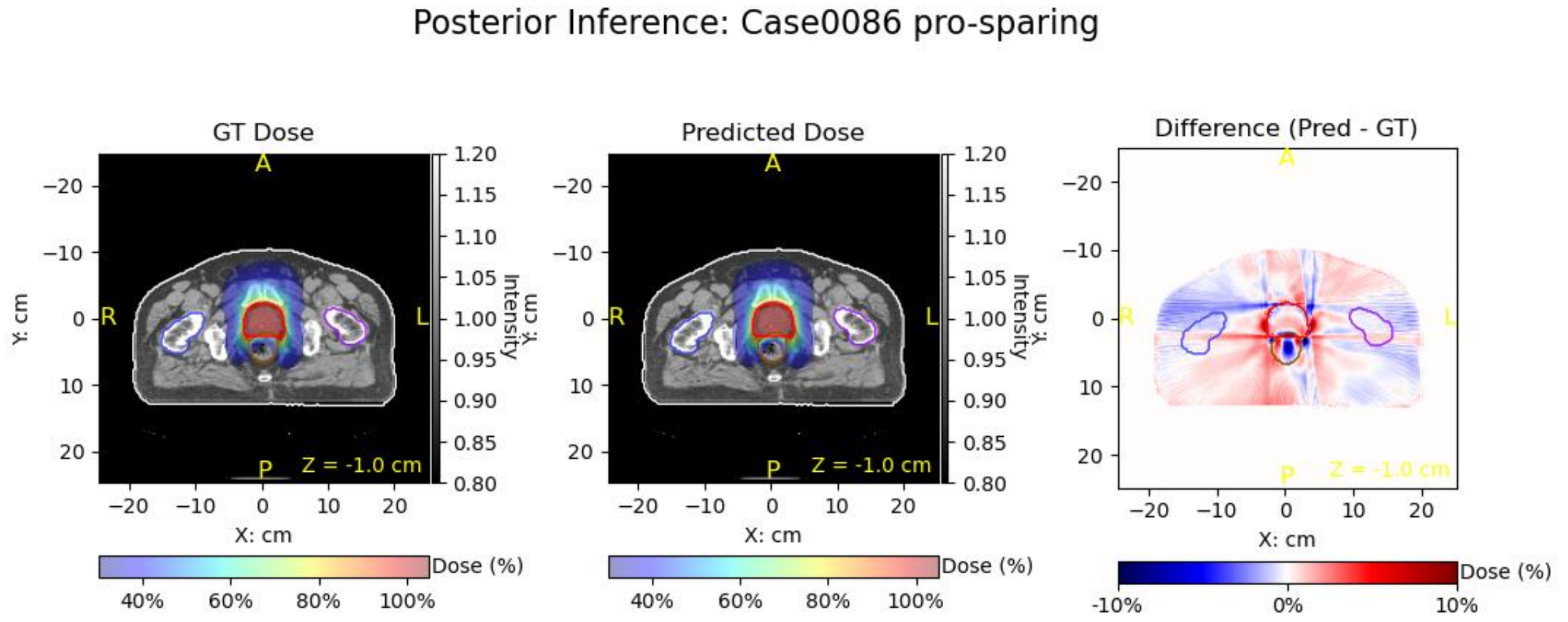

(c) DVH comparison for GT doses and posterior inference results on different trade-offs

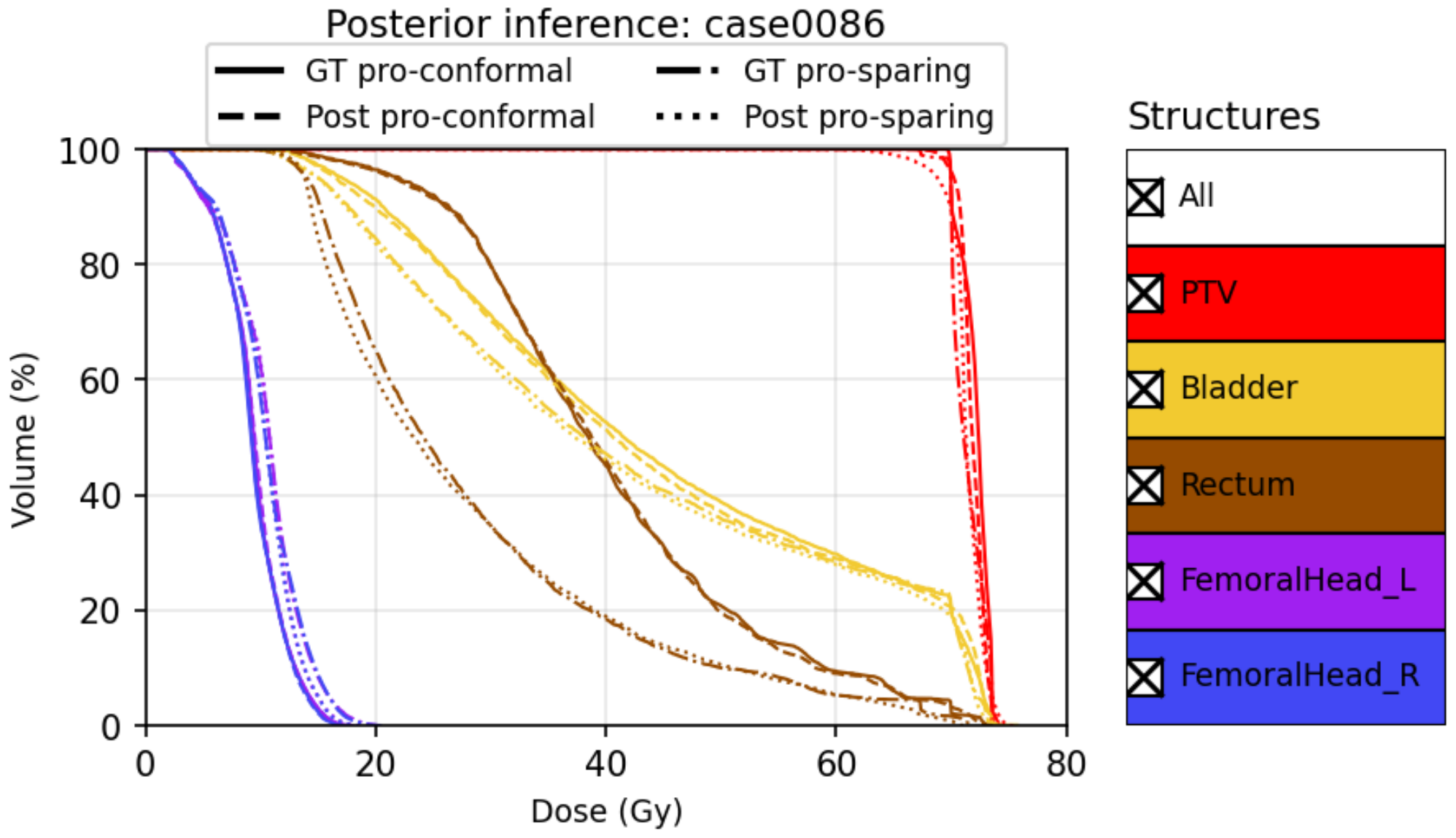

Figure 7. Posterior inference. Comparison of dose distributions and dose-volume histograms (DVHs) between ground truth (GT) doses and posterior inference predictions. Results of this representative test case are presented here and in the subsequent dose-comparison figures.

Table 1. Posterior inference: dose reconstruction results**.** Dose metrics and gamma passing rates (GPRs) for predictions are compared with the corresponding pro-conformal and pro-sparing ground truth (GT) plans. GT and predicted dose metrics and GPRs are reported as mean ± standard deviation across 31 patients. Mean absolute error (MAE) is the average of the patient-wise absolute errors. Other abbreviation: planning target volume (PTV).

| Trade-off type | Pro-conformal | | | Pro-sparing | | |
| --- | --- | --- | --- | --- | --- | --- |
| Dose Metrics | GT | Prediction | MAE | GT | Prediction | MAE |
| PTV D95[%] | 99.9±0.02 | 99.9±0.5 | 0.4 | 99.9±0.06 | 99.4±0.8 | 0.7 |
| PTV homogeneity [%] | 94.9±0.1 | 93.4±0.4 | 1.4 | 94.4±0.8 | 92.6±1.2 | 1.9 |
| Rectum Dmean [Gy] | 43.1±5.8 | 42.4±5.4 | 0.9 | 37.8±7.4 | 39.1±6.9 | 1.4 |
| Rectum D2cc [Gy] | 67.2±6.1 | 66.8±6.0 | 1.0 | 63.7±8.1 | 65.0±7.1 | 1.9 |
| Bladder Dmean [Gy] | 36.4±6.2 | 36.9±6.3 | 0.6 | 36.7±5.8 | 36.9±5.8 | 0.6 |
| Bladder D2cc [Gy] | 72.5±0.8 | 72.3±1.2 | 0.6 | 72.4±0.8 | 72.2±1.1 | 0.6 |
| GPR 2mm/2% | 96.8±2% | | | 96.1±4.0% | | |
| GPR 3mm/3% | 99.4±0.4% | | | 99.0±1.8% | | |

### *3.2.2 Prior inference (population-average prediction)*

Prior inference generated one population-average dose per test patient, compared with both GT plans in Table 2. The predicted mean rectum dose was 41.7 Gy, between the GT pro-conformal and pro-sparing means of 43.1 and 37.8 Gy, with MAEs of 2.4 and 4.2 Gy. The corresponding GPRs were 87.7% and 85.3% at 2mm/2%, and 95.3% and 93.6% at 3mm/3%. PTV D95 was 99.8%, with an MAE of 0.3% against either plan type. Thus, the baseline reproduced target coverage but not the two distinct rectum-sparing preferences.

Table 2. Prior inference: population-average prediction results. One population-average prediction per patient is compared with both the pro-conformal and pro-sparing GT plans.

| Trade-off type | Population-average | Pro-conformal | | Pro-sparing | |
| --- | --- | --- | --- | --- | --- |
| Dose Metrics | Prediction | GT | MAE | GT | MAE |
| PTV D95[%] | 99.8±0.4 | 99.9±0.02 | 0.3 | 99.9±0.06 | 0.3 |
| PTV homogeneity [%] | 93.5±0.3 | 94.9±0.1 | 1.4 | 94.4±0.8 | 1.1 |
| Rectum Dmean [Gy] | 41.7±4.5 | 43.1±5.8 | 2.4 | 37.8±7.4 | 4.2 |
| Rectum D2cc [Gy] | 66.3±5.6 | 67.2±6.1 | 1.3 | 63.7±8.1 | 2.6 |
| Bladder Dmean [Gy] | 37.8±6.1 | 36.4±6.2 | 1.5 | 36.7±5.8 | 1.5 |
| Bladder D2cc [Gy] | 72.3±1.1 | 72.5±0.8 | 0.6 | 72.4±0.8 | 0.6 |
| GPR 2mm/2% | --- | 87.7±5.0% | | 85.3±9.1% | |
| GPR 3mm/3% | --- | 95.3±2.6% | | 93.6±5.9% | |

In Figure 8, the population-average prediction was intermediate between the two GT doses. The pro-conformal GT dose was approximately 5% higher in the rectum and posterior tissue, whereas the pro-sparing GT dose was more than 10% lower in those regions and higher near the femoral heads. The rectum DVH likewise lay between the two GT curves. This intermediate behavior did not occur for every patient (supplementary Figure S2). Although each plan type used common optimization settings across patients, patient-specific geometry affected the achieved degree of rectum sparing. For example, both GT mean rectum doses were below the baseline in Case0016 and above it in Case0079 (supplementary Figures S5 and S6). Across the test cohort, however, the population-average mean dose remained between the two types of GT doses.

(a) Prior inference prediction with population-average trade-off vs GT doses with pro-conformal and pro-sparing trade-offs

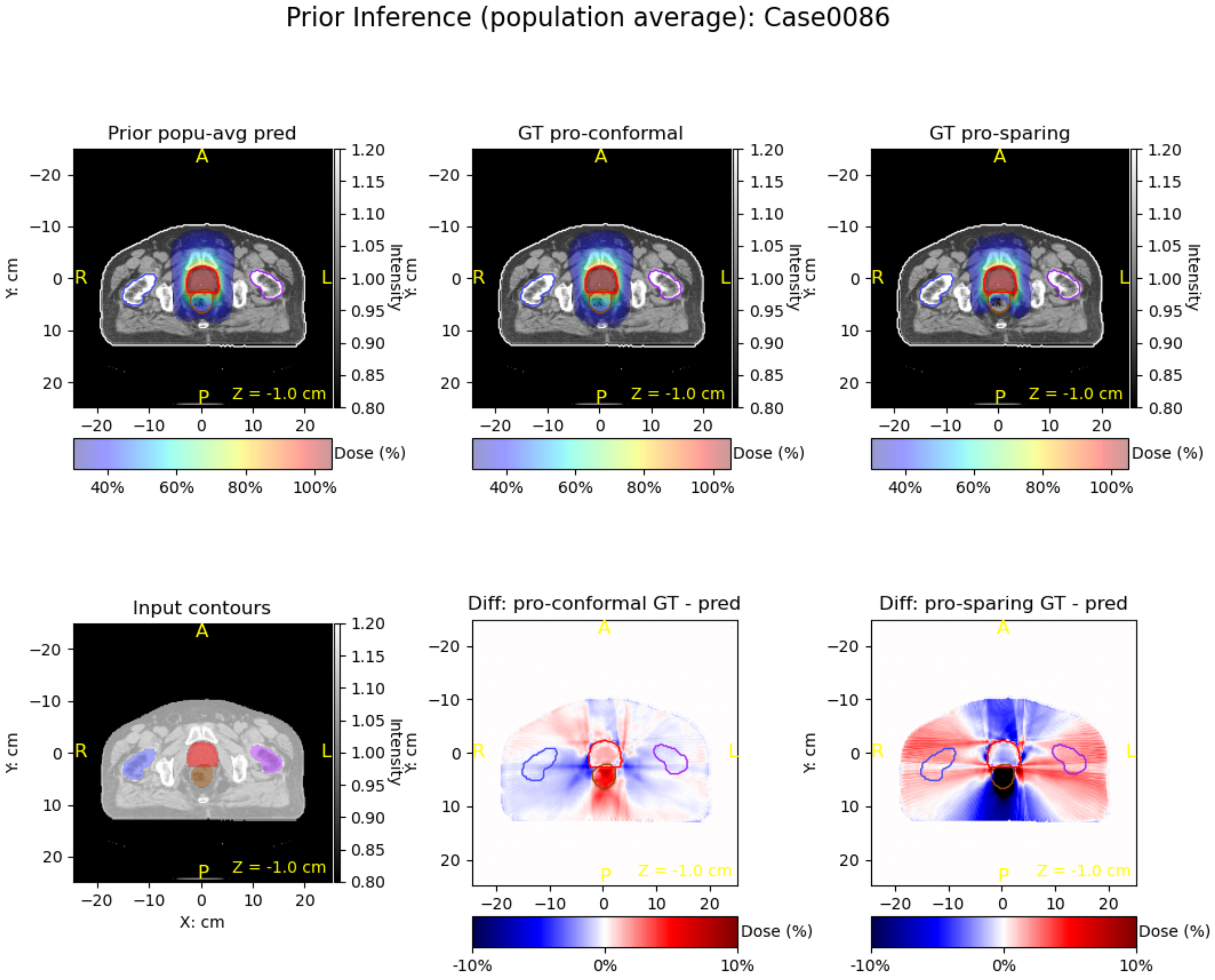

(b) DVH comparison for the prior inference prediction and GT doses with different trade-offs

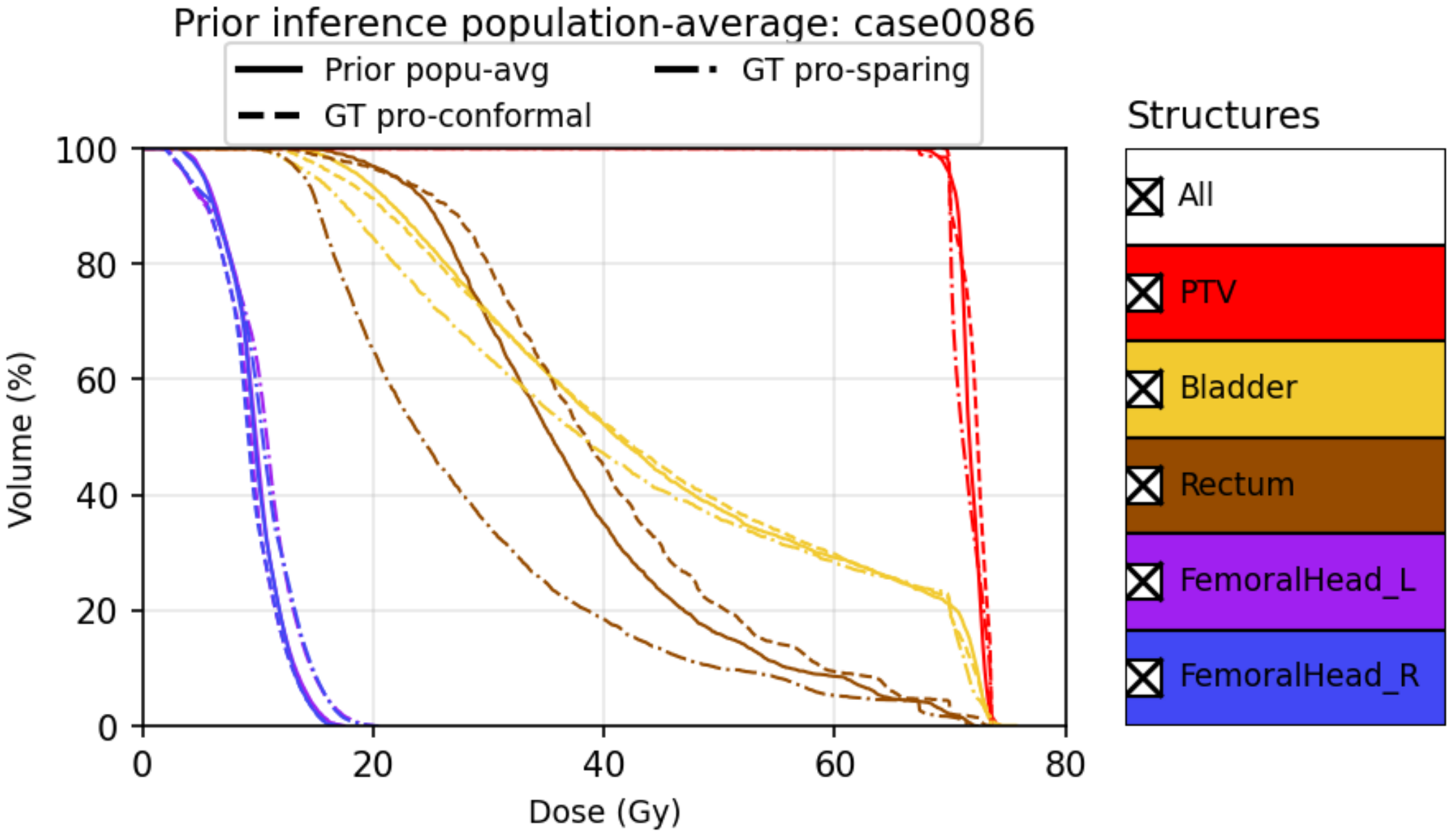

Figure 8. Prior inference. Comparison of dose distributions and DVHs between the population-average prediction and the pro-conformal and pro-sparing GT doses.

### ***3.2.3 Trade-off feature extraction***

We first examined whether features for different trade-off types can be separated in feature space and if the input doses and extracted features are correlated. We then selected a training case as the reference case and extracted features to guide the prediction for patients in the test set.

Principal component analysis (PCA) of central-slice $\Delta z$ vectors extracted from the 31 test patients (62 paired plans) showed a systematic difference between two trade-off types primarily along the first principal component (PC), PC1, which explained 62.4% of feature variance. In a separate PCA of $\Delta z$ vectors extracted from all in-field slices in the test set, the PC1 score averaged within each plan correlated with mean rectum dose of that plan minus population-average prediction ($r=0.921$, $R^2=0.848$). Thus, displacement from the baseline in feature space was associated with displacement in dose space. Supplementary Section S1 and Figures S1-S3 provide the methods and complete results. This feature analysis is mainly for answering Q1, demonstrating different features correlate to different doses. It is not related to answering Q3.

For application to new patients (Q3), we selected one training case as the reference case after running prior inference on the training cohort. Its pro-conformal and pro-sparing plans had mean rectum doses of 39 and 25 Gy, respectively, with a population-average prediction of 36 Gy, lying between the two reference plans. Algorithm 3 extracted feature displacements from those plans. To extend the trade-off range without extrapolation, two additional reference plans were optimized by further increasing or decreasing the weight of rectum objective and feature displacements were extracted. The four reference plans and the population-average prediction (with $\Delta z = 0$) provided five reference trade-off types: more-conformal, pro-conformal, population-average, pro-sparing, and more-sparing.

### ***3.2.4 Trade-off-guided prediction***

#### *3.2.4.1 Direct application of trade-off displacements*

Figure 9 and its accompanying movie in supplementary material illustrate direct trade-off-guided prediction, which answer the first part of Q3. With test-patient anatomy and anatomy-conditioned $z_p$ fixed, the selected reference displacement $\Delta z$ is added as $z = z_p + \Delta z$, without additional scaling. Changing the reference trade-off displacement changes the spatial dose pattern predicted for the test patient.

To quantify this effect, we compared the population-average, pro-conformal, and pro-sparing predictions across all 31 test patients guided by the reference case. The respective in-field mean rectum doses were 41.7±4.5, 43.5±4.6, and 34.6±4.7 Gy, while PTV D95 values were 99.8±0.4, 100.2±0.4, and 98.8±0.4%. Values are reported as mean ± standard deviation across patients. Applying the reference guidance of pro-conformal trade-off increased mean rectum dose for all test cases by 1.8±0.3Gy from population-average baseline, while applying pro-sparing guidance reduce it for all cases by 7.1±0.8Gy. Switching from the pro-conformal to the pro-sparing reference guided prediction reduced the cohort-average mean rectum dose by 9.0 Gy, accompanied by a modest 1.4% decrease in PTV D95. The spatial dose redistribution illustrated by the movie in Figure 9 is consistent with greater contribution from lateral beam angles and reduced contributions from anterior and posterior angles in the pro-sparing setting.

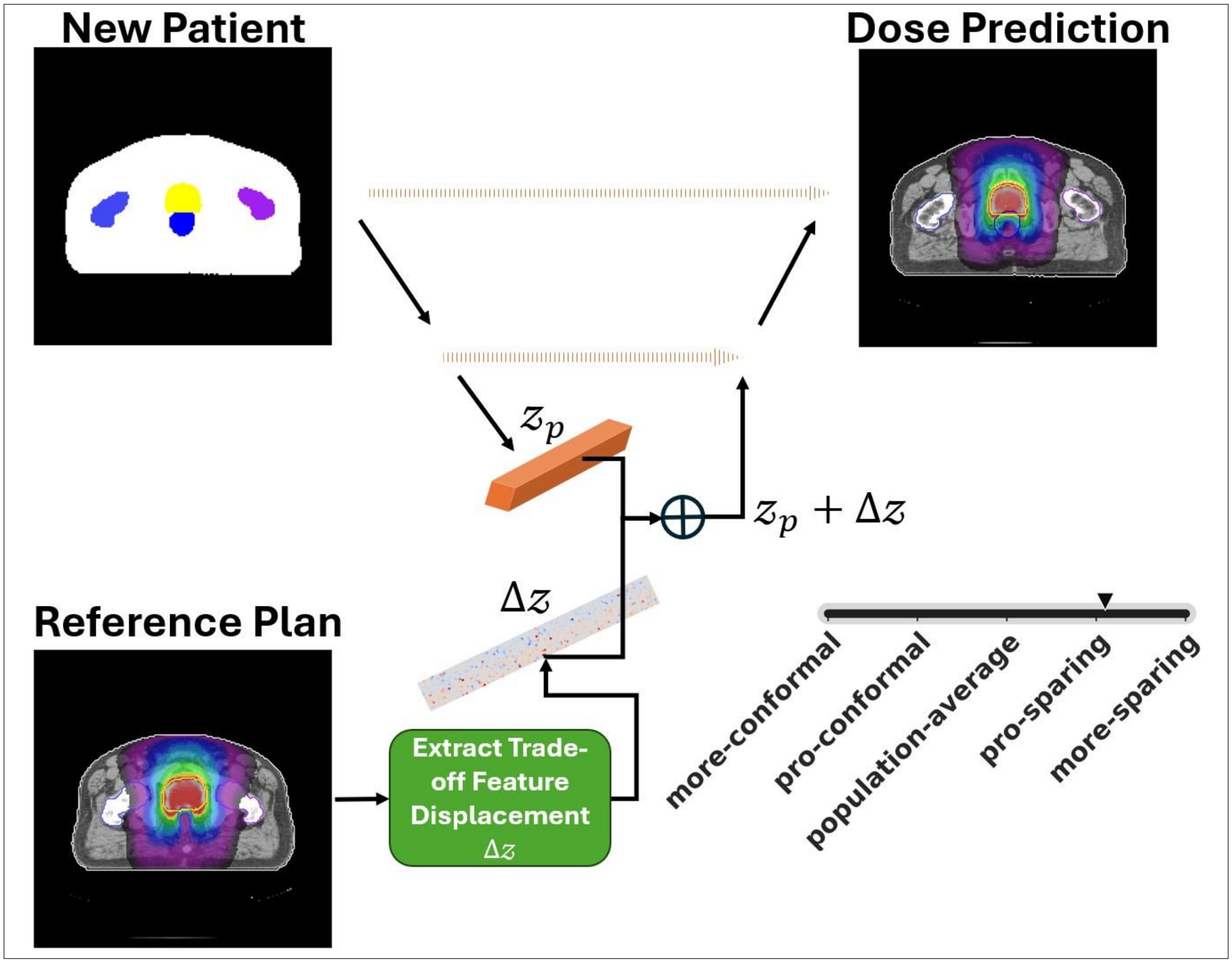

Figure 9. Direct trade-off-guided dose prediction. The static frame shows the pro-sparing setting. The accompanying movie illustrates synchronous changes in reference dose, extracted trade-off displacement vector (reshaped to 16 rows for visualization), and predicted dose as the reference trade-off varies from more-conformal to more-sparing. The reference case is described in Section 3.2.3; the test patient is the representative case used in the preceding comparisons. Dose colorwash spans 20%-105%.

#### *3.2.4.2 Prediction accuracy measured by surface fitting*

Surface fitting measured prediction accuracy against each test patient’s pro-conformal and pro-sparing GT plans, which answered the second half of Q3. The five predictions were interpolated by solving Eqn (6) independently for each slice, then compared with GT using gamma analysis, DVHs, and dose metrics. The population-average prediction served as the baseline. Per-case prediction and surface fitting took approximately 7-15 seconds, depending on the number of in-field slices. This included geometry matching, feature retrieval, baseline and trade-off-guided predictions, and SLSQP fitting. Reference feature extraction was performed offline and was not included.

Table 3 summarizes the agreement between the nearest surface-fitted predictions and the GT plans. The predicted mean rectum doses were 41.6 Gy and 38.8 Gy for the pro-conformal and pro-sparing GT plans, respectively, with MAEs of 1.6 Gy and 1.3 Gy. These errors were lower than those of the population-average predictions in Table 2, which were 2.4 Gy and 4.2 Gy. Patient-wise paired absolute errors were compared using one-sided Wilcoxon signed-rank tests, yielding $p = 0.0008$ for the pro-conformal plans and $p = 3 \times 10^{-8}$ for the pro-sparing plans. One-sided tests reflected the prespecified hypothesis that trade-off-guided prediction would reduce errors relative to the population-average baseline. Mean bladder dose MAEs also decreased from 1.5 Gy (population-average baseline) for both plan types to 0.6 Gy and 0.5 Gy, respectively, with corresponding $p$ values of 0.0004 and 0.0003.

Spatial dose agreement also improved. The cohort-mean GPRs reached 93.0% and 92.9% at 2mm/2% for the pro-conformal and pro-sparing plans, respectively, representing increases of 5.3% and 7.6% over the population-average baseline. At 3mm/3%, the corresponding GPRs were 97.9% and 97.8%, with improvements of 2.6% and 4.2%. GPR improved in all 31 test patients for both trade-off types and both gamma criteria, giving a one-sided sign-test $p$ value of $1/2^{31}$.

Target coverage remained close to GT, with predicted PTV D95 values of 99.9% and 99.4% and MAEs of 0.4% and 0.6% for the pro-conformal and pro-sparing plans, respectively. PTV homogeneity remained slightly lower than GT, with MAEs of 1.5% and 2.0%. Rectum D2cc MAEs decreased from 1.3 Gy and 2.6 Gy for the population-average baseline to 1.1 Gy and 1.8 Gy, while bladder D2cc MAEs remained 0.6 Gy for both plan types.

Table 3. Prior inference with trade-off: surface-fitting results. Dose metrics and GPRs for the surface-fitted predictions, evaluated against the corresponding GT plans.

| Trade-off type | Pro-conformal | | | Pro-sparing | | |
| --- | --- | --- | --- | --- | --- | --- |
| Dose Metrics | GT | Prediction | MAE | GT | Prediction | MAE |
| PTV D95[%] | 99.9±0.02 | 99.9±0.5 | 0.4 | 99.9±0.06 | 99.4±0.7 | 0.6 |
| PTV homogeneity [%] | 94.9±0.1 | 93.3±0.4 | 1.5 | 94.4±0.8 | 92.5±1.3 | 2.0 |
| Rectum Dmean [Gy] | 43.1±5.8 | 41.6±5.2 | 1.6 | 37.8±7.4 | 38.8±6.4 | 1.3 |
| Rectum D2cc [Gy] | 67.2±6.1 | 66.5±6.1 | 1.1 | 63.7±8.1 | 64.8±7.1 | 1.8 |
| Bladder Dmean [Gy] | 36.4±6.2 | 36.7±6.2 | 0.6 | 36.7±5.8 | 36.6±5.9 | 0.5 |
| Bladder D2cc [Gy] | 72.5±0.8 | 72.2±1.2 | 0.6 | 72.4±0.8 | 72.2±1.1 | 0.6 |
| GPR 2mm/2% | 93.0±4.2% | | | 92.9±4.1% | | |
| GPR 3mm/3% | 97.9±1.7% | | | 97.8±1.9% | | |

Figure 10 shows the surface-fitted predictions for the same representative test case. Fitted trade-off-guided predictions reduced the baseline’s approximately 5% rectum underestimation for the pro-conformal GT and approximately 10 Gy rectum overestimation for the pro-sparing GT. Spatial dose differences and DVHs both showed closer agreement. Supplementary Figures S7 and S8 show the corresponding results for the two atypical cases mentioned in Section 3.2.2.

(a) Compare pro-conformal GT dose distribution to prior inference population-average prediction, and the surface-fitted prior inference prediction for pro-conformal trade-off

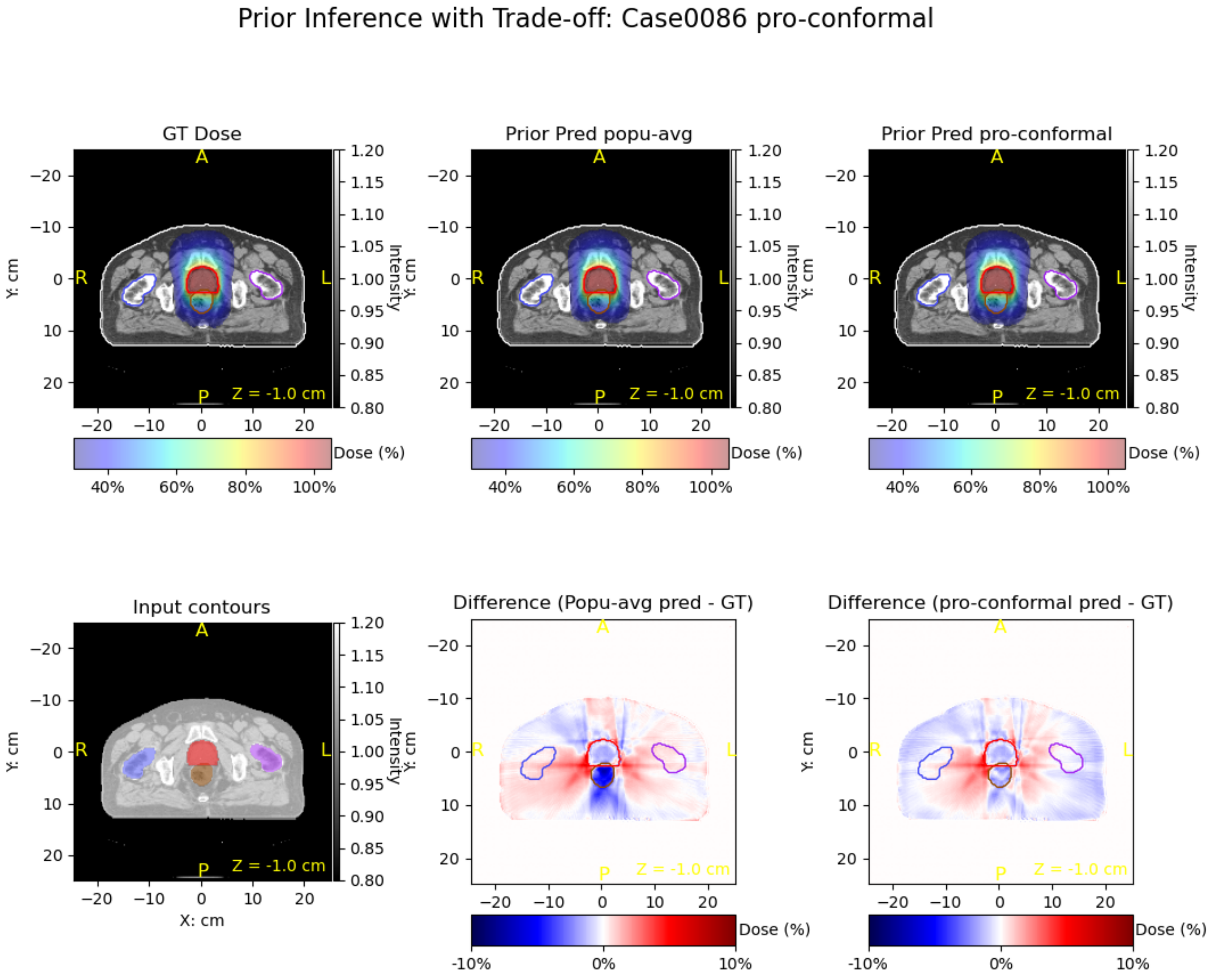

(b) Compare pro-conformal GT DVH to prior inference population-average prediction, and the surface-fitted prior inference prediction for pro-conformal trade-off

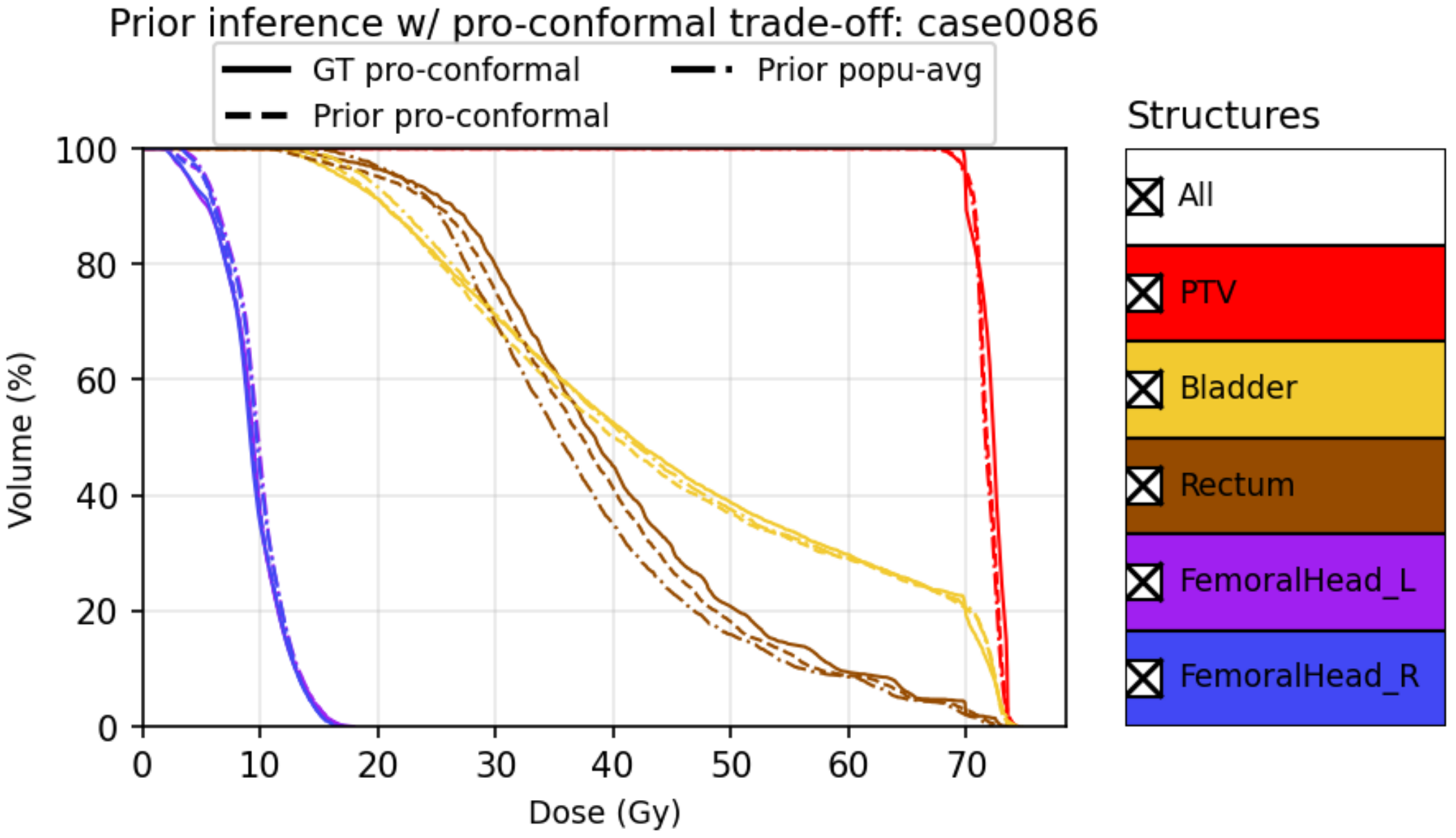

(c) Compare pro-sparing GT dose distribution to prior inference population-average prediction, and the surface-fitted prior inference prediction for pro-sparing trade-off

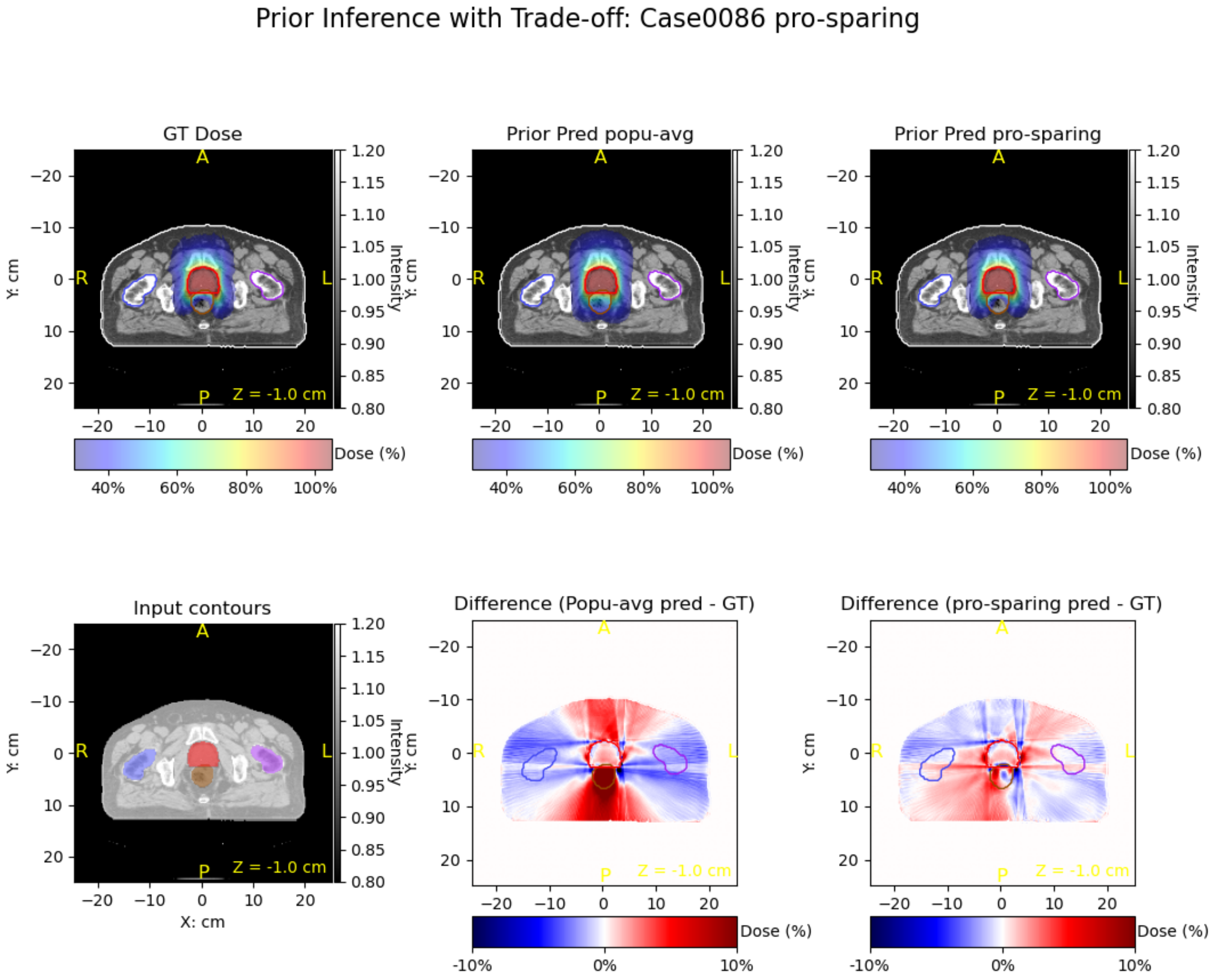

(d) Compare pro-sparing GT DVH to prior inference population-average prediction, and the surface-fitted prior inference prediction for pro-sparing trade-off

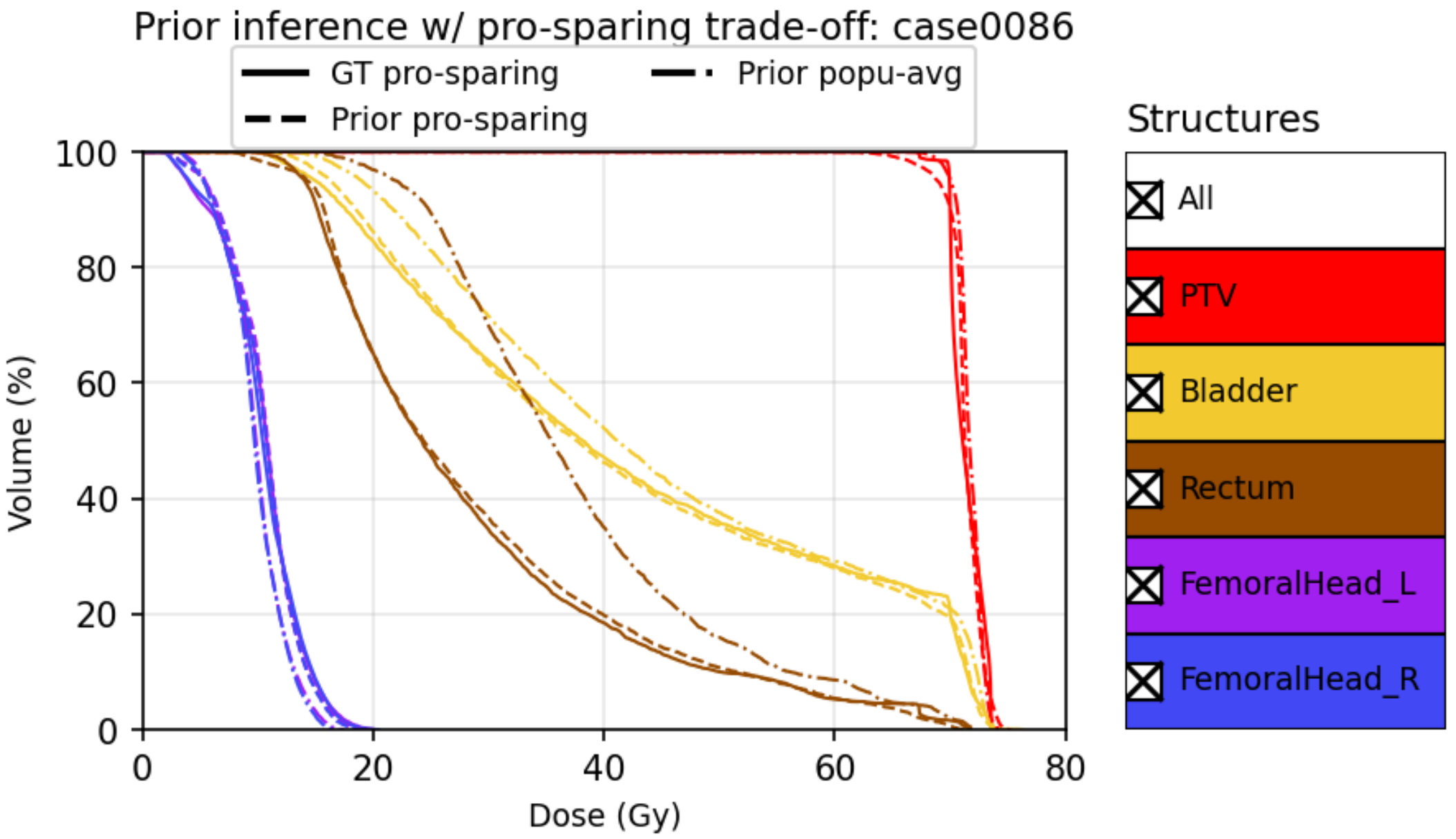

Figure 10. Prior inference with trade-off. Comparison of dose distributions and DVHs between GT doses and the closest surface-fitted trade-off-guided predictions

# 4 Discussion

Treatment planning often involves back-and-forth consultation between physicians and dosimetrists to find a desired balance between competing objectives. Predicting trade-off variation before dosimetry planning may support earlier exploration of the desired trade-off. DeepTuning extends the reference-guided approach from DVH prediction[1] to spatial dose prediction. With this framework established, we now return to the four questions posed in the Introduction to examine how far the evidence provided by this proof-of-concept study answers each of them.

## Q1: Given a reference dose distribution, can a neural network learn a latent representation containing trade-off information? How can the accuracy of the extracted features be evaluated?

**Feature learning.** Dose reconstruction provides the mechanism for learning trade-off information. For the same patient anatomy, the prior encoder receives contours but not the reference dose and therefore cannot determine which dose distribution should be reconstructed. The dose-specific information needed to distinguish plans with different trade-offs must enter through the posterior representation. Minimizing the reconstruction loss therefore trains the posterior encoder to extract information that differentiates the reference doses while the shared decoder learns to reconstruct the corresponding spatial dose distributions. The present study demonstrated this learning scheme using paired pro-conformal and pro-sparing plans. However, the learning principle does not inherently require discrete trade-off labels because the dose distribution itself provides the supervision. It can therefore, in principle, be extended to a broader and more continuous range of trade-offs. Feature analysis in supplementary Section S1 provides additional evidence that the learned representations contain dose-related trade-off information: the dominant feature displacement was associated with the displacement in mean rectum dose from the population-average prediction, with a Pearson correlation coefficient of $r=0.921$.

**Accuracy evaluation.** Because a predefined GT trade-off feature does not exist, the accuracy of an extracted feature cannot be measured directly in feature space. We therefore evaluated it through dose reconstruction on unseen patients. Reconstruction accuracy is an end-to-end measurement of whether the posterior encoder extracts adequate information from the reference dose and whether the decoder can use that information, together with the anatomical features, to reconstruct the spatial dose distribution. These two components are intentionally evaluated jointly because a trade-off representation is useful only if it guides accurate reconstruction in dose space. The posterior inference results demonstrate the feasibility of this feature learning and reconstruction process in the studied prostate VMAT setting. Future development should investigate more capable encoder and decoder architectures. Follow-up studies should evaluate DeepTuning in more complex anatomical sites, such as the esophagus and head and neck, and with more diverse trade-off modes.

## Q2: Does the representation depend on (a) absolute patient position and (b) relative patient geometry?

**Absolute patient position.** Translating the patient anatomy and dose distribution together within the input image changes their absolute positions but does not change the relationships between PTV and OARs or the associated trade-off dose pattern. To this end, DeepTuning vectorized trade-off representation, reduced absolute position information by Top/Bottom-$K$ pooling, and incentivized translational invariance in the loss function. During training, the invariance loss of $z_q$ decreased to approximately $2 \times 10^{-4}$, about 1.5 orders of magnitude below its initial value in Figure 6(c). The translational invariance loss of $\Delta z$, although not directly penalized, decreased similarly in Figure 6(d). We suspect directly incorporating the translational invariance of $\Delta z$ into the loss function will lead to similar results but further experiment is needed to confirm it.

Figure 11(a)-(d) illustrate the remaining dependence after training. The same reference anatomy and dose were cropped either with the $48cm \times 48cm$ patch centered on the PTV or shifted diagonally by 16 pixels ($4cm$ in both directions). Trade-off feature displacements $\Delta z$ were then extracted from each patch. They contained the same anatomical relationships and dose pattern but placed them at different absolute positions within the input patch. Figure 11(e) quantifies the resulting difference using angular distance, defined as the arccosine of cosine similarity. The angular distance exhibited a 32-pixel period, with the largest difference at the 16-pixel half-period shift. This behavior is consistent with the five down-sampling operations in the encoders: a 32-pixel input translation corresponds to a one-pixel translation in the deepest feature map, whereas the feature varies the most at half-period shift. These results are further discussed in supplementary Section S2.2 and Figure S4 and are consistent with prior computer vision research[30]. Thus, dependence on absolute patient position was reduced through the network design and training loss, but was not completely eliminated. Its effect on the resulting dose predictions is discussed under Q4.

**Relative patient geometry.** In contrast, dependence on relevant patient geometry is expected. Both the prior and posterior representations are conditioned on the contours of the reference patient, and their subtraction is not assumed to remove this dependence completely. At minimum, the set of OARs present determines which competing objectives exist on an axial slice. Structure volumes and the distances, overlap, and orientations between the PTV and OARs further affect how a trade-off can be expressed in the dose distribution. Two slices with different sets of OARs therefore represent different trade-off problems and have different trade-off feature displacement.

The PCA results in supplementary Figure S1 provide indirect evidence consistent with this interpretation. For paired pro-conformal and pro-sparing plans from the same patient, the feature representations largely overlapped in the PC2-PC3 plane, while their positions varied among patients. This suggests that PC2 and PC3 contain patient-dependent information shared by the two plans from the same patient, potentially including inter-patient anatomical differences, whereas the change in trade-off preference was expressed predominantly along PC1.

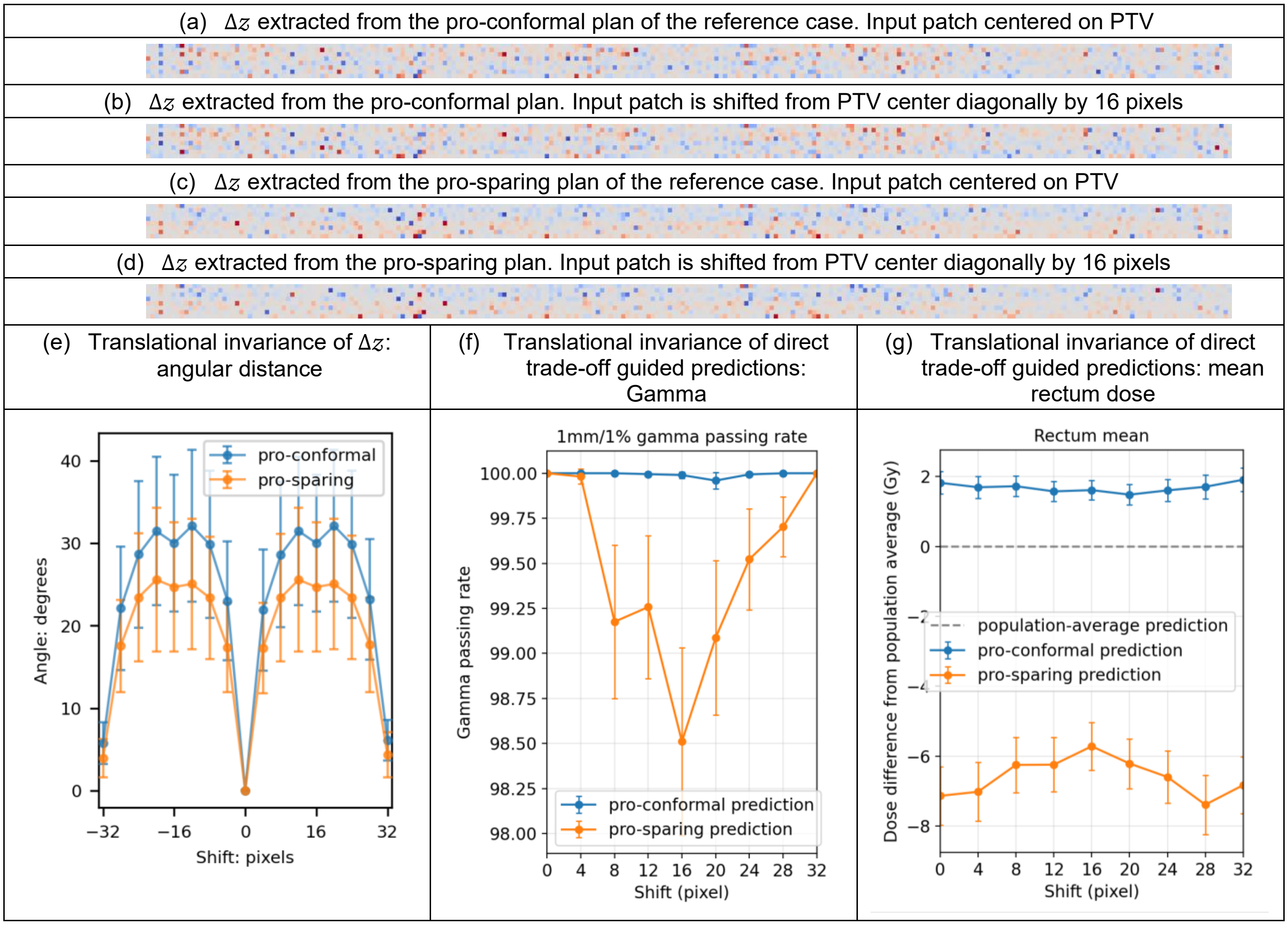

Figure 11. Positional sensitivity of trade-off displacements and predictions. Panels (a)-(d) show $\Delta z$ reshaped into an 8 by 256 matrix for visualization, extracted from the central reference slice with patches centered on PTV or shifted diagonally by 16 pixels (4 cm along each axis). Panel (e) shows angular distance, defined as the arccosine of cosine similarity, between features derived from centered and shifted reference patches; dots and bars represent mean and standard deviation across in-field slices of the reference patient. Panel (f) compares the direct reference-guided predictions on 31 test patients using shifted and centered reference features using 1 mm/1% gamma. Panel (g) shows predicted in-field mean rectum dose minus each patient’s population-average prediction. Dots and bars in (f) and (g) represent mean and standard deviation across 31 test patients.

### Q3: Can reference-derived features alter the trade-off of dose predictions for new patients? How can prediction accuracy be measured?

**Reference trade-off guidance.** The direct trade-off guidance results in Section 3.2.4.1 demonstrate that reference-derived feature displacements can alter predictions for new patients in the studied prostate VMAT setting. Applying the pro-conformal and pro-sparing displacements from the selected reference case changed the cohort-average in-field mean rectum dose by 9.0 Gy. This result shows that changing the feature guidance produces a systematic and clinically interpretable change in the predicted dose distribution.

**Prediction accuracy measure.** For a prospective patient without an optimized plan or a retrospective patient with one clinical plan, dose-mimicking optimization would provide a natural way to determine whether the à la carte predictions by the direct trade-off guidance can be converted to deliverable plans. The present retrospective dataset, however, contained multiple independently optimized plans for every test patient and therefore allowed prediction accuracy to be evaluated directly in dose space without performing additional dose mimicking. A direct comparison between a prediction and an optimized plan with the same nominal pro-conformal or pro-sparing label would not necessarily provide a fair accuracy measurement. Trade-off is inherently continuous, whereas these labels describe broad directions rather than a consistent trade-off achieved in every plan. Supplementary Figure S2 illustrates this issue: plans with the same label can lie on different sides of the population-average prediction depending on patient anatomy and the achieved degree of rectum sparing. We therefore interpolated the direct predictions to construct a predicted Pareto-like surface and used surface fitting to locate the interpolation corresponding most closely to each available GT plan. This interpolation-based evaluation is supported by the general surface-comparison principle described in the literature[31]. Interpolation weights were determined separately for each axial slice, consistent with the level at which DeepTuning generates its trade-off predictions. Imposing a common set of weights across all slices would require corresponding direct reference-guided predictions at every slice; that correspondence is not assumed in the broad reference setting.

### Q4: How do dependencies on (a) absolute position and (b) relative patient geometry affect trade-off-guided predictions for new patients?

**Absolute patient position.** To evaluate the effect of residual position dependence in dose space, trade-off feature displacements were extracted from reference patches placed at different absolute positions and then used to directly guide the predictions for 31 test patients. Predictions were sorted by two trade-off types and the absolute position of reference patches, measured by the diagonal translation from PTV center to patch center. The contour patch inputs for test patients are always centered by PTV. Predictions generated using features derived from the shifted references were compared with predictions generated using features derived from PTV-centered reference, rather than with GT. The pro-conformal predictions were highly stable, with cohort-average 1mm/1% GPR remaining above 99.9%. The pro-sparing predictions were more sensitive, with the minimum cohort-average GPR reaching approximately 98.5% at the 16-pixel shift (Figure 11(f)). Although mean rectum dose fluctuates with translation, curves for two trade-offs remained distinct and on opposite sides of the population-average baseline (Figure 11(g)). Residual position sensitivity therefore perturbed reference-guided predictions but the intended trade-off distinction was not erased. One possible explanation to the greater sensitivity in pro-sparing setting is that it is farther away from the population-average baseline and the perturbance could have been amplified. This remains hypothesis.

Reducing sensitivity to absolute patient position is also crucial for reference guidance because the reference and query patients may occupy different positions within their respective images. One could argue that two patients can be aligned by PTV center, but all anatomical structures cannot be perfectly aligned between different patients by translation alone. In an ablation study which will be reported in a separate article, improving translational invariance jointly improved prediction accuracy in the surface-fitting evaluation by 1.5% GPR (2mm/2%), even when the reference patient and test patients were aligned by PTV center. The separate ablation study also showed a model with hyperparameters (eg: $K = 1$) that don’t account for translational invariance predicted erroneous dose patterns when reference and test patients are offset by 16 pixels. These results support the practical value of reducing absolute-position dependence for reference guidance. The necessity of reducing that dependence could be better demonstrated in esophageal or head-and-neck cases, where PTV-centered alignment strategy leaves greater residual mismatch. This is a hypothesis that will be evaluated when those sites are trained.

**Relative patient geometry.** The present study provides an initial answer regarding its effect on prediction accuracy but does not generate enough results to quantify it. As mentioned in prior work about prostate dose prediction[19], pelvic anatomy has a comparatively consistent arrangement among patients. The surface-fitting analysis in Section 3.2.4.2 showed the guidance from one single reference case has significantly improved the prediction accuracy compared to population-average baseline. However, it does not establish that one reference is sufficient in other prostate datasets or plans in other anatomical sites. The next step is therefore to propose more informative geometry descriptors, evaluate multiple reference cases, quantify the correlation between geometry similarity and prediction accuracy, and identify a similarity threshold for reference selection. Esophageal and head-and-neck cases, which contain greater inter-patient geometry variation, will provide a better test bed to answer this question. The resulting correlation and threshold will be particularly important for extending the present single reference setting to the broad reference setting, in which one or more geometrically similar slices from multiple reference patients could be selected to provide guidance for each query slice.

In addition to the limitation and future work mentioned in the answers to Q1-Q4, three additional practical limitations define the next stage of development. First, the current implementation is slice based, and the final dose volume is assembled from predictions of individual axial slices. This design was used in the present proof-of-concept study to exploit the approximate separability of axial dose distributions in coplanar arc therapy. When two axial planes are separated along the superior-inferior direction and the effects of beam divergence and lateral scatter are sufficiently small, doses on those two planes are contributed by two independent sets of beamlets. This point was illustrated by rotational coplanar delivery systems such as NOMOS Peacock’s serial system[32,33] and TomoTherapy’s helical system[34,35]. Future work should extend DeepTuning to a 2.5D architecture for coplanar plans, to better account for beam divergence, lateral scatter, and trade-offs between neighboring structures in the superior-inferior direction. Extension to 3D architecture will be needed for noncoplanar plans.

Second, the present study does not implement a user interface for trade-off exploration. In the broad reference setting, trade-off displacement features could be prepared offline from multiple historical patients, each with one or more plans representing clinically desired trade-offs. For a new patient, the number of direct reference-guided dose predictions available for each query slice could vary according to the reference slices successfully matched and the plans available for those slices. Direct reference-guided prediction would therefore comprise a population-average dose volume and a collection of trade-off-guided dose distributions for each slice, rather than necessarily a fixed set of corresponding dose volumes as in the present proof of concept in single reference setting. A front-end interface and a back-end optimization module would be needed to interpolate among the slice-level predictions and assemble a coherent dose volume. One possible interface could follow conventional multicriteria optimization (MCO) navigation: the population-average prediction would provide the initial balanced dose in a volume representation, and sliders would represent user-defined volumetric dose objectives such as DVH metrics to explore. In response to user input, the slice-specific interpolation weights could be optimized jointly and in real time by solving an optimization problem driven by the user-selected volumetric objectives and a constraint on inter-slice dose continuity. This engineering problem remains to be solved. The surface-fitting evaluation based on Eqn (6) provides a simplified retrospective analogue of this problem. The GT dose supplied a voxel-wise dose objective and, as a continuous dose volume, indirectly constrained inter-slice continuity. However, the current fitting did not explicitly couple the interpolation weights of neighboring slices. Whether the proposed joint optimization can support real-time trade-off exploration remains to be evaluated.

Third, DeepTuning predicts dose distributions rather than treatment plans with delivery parameters. Further evaluation of clinical applicability should include dose-mimicking optimization of both the population-average prediction and any interpolated dose selected during exploration. The doses calculated from the optimized plan should then be compared with the corresponding predicted doses to quantify the differences and assess their clinical significance.

Overall, this study shows that reference-guided trade-off prediction can be extended from DVHs to spatial dose distributions in the studied prostate VMAT setting. DeepTuning learned dose-specific feature displacements from reference plans, used them to alter predictions for new patients, and evaluated the resulting predictions through reconstruction and surface fitting. The results also clarify the different roles of absolute patient position and relative patient geometry: dependence on absolute position should be reduced, whereas dependence on relevant anatomy is expected and motivates geometry-based reference matching. The evidence is limited to one prostate dataset, one prescription scheme, one selected reference case, and a 2D implementation. Within those boundaries, the study establishes the feasibility of the proposed feature learning and reference guidance approach and provides a clear path toward broader geometry validation, volumetric modeling, and interactive trade-off exploration.

# 5 Conclusion

DeepTuning extends reference-guided trade-off prediction from DVHs to spatial dose distributions. Posterior reconstruction supports learning useful trade-off features, while feature displacements guide the direct trade-off predictions for new patients. Surface fitting provides an approach to measuring their accuracy. The representation is designed to suppress absolute position dependence while retaining geometry-dependent trade-off information. Residual position sensitivity had limited effects on the evaluated predictions. Evaluating DeepTuning across more anatomical sites and quantifying the effect of geometry dependence on prediction accuracy are the principal next steps.

# Acknowledgements

WL and MC were supported in part by NIH grants R01CA280135 and 1R01EB034691-01

Corresponding authors: Lin Ma: ma.lin2@mayo.edu | Weiguo Lu: weiguo.lu@utsouthwestern.edu

## References

1. Zhang J, Ge Y, Sheng Y, et al. Knowledge-Based Tradeoff Hyperplanes for Head and Neck Treatment Planning. *International Journal of Radiation Oncology*Biology*Physics*. 2020;106(5):1095-1103. doi:10.1016/j.ijrobp.2019.12.034

2. Tohyama N, Okamoto H, Shimomura K, et al. A national survey on the medical physics workload of external beam radiotherapy in Japan. *J Radiat Res*. 2023;64(6):911-925. doi:10.1093/jrr/rrad070

3. Li T, Kuusela E, Ruokokoski E, et al. Dynamic modulated arc therapy (DMAT): A time-aware, modulation-steered optimization framework for next-generation radiotherapy delivery. *Journal of Applied Clinical Medical Physics*. 2026;27(9):e70764. doi:10.1002/acm2.70764

4. Cardan RA, Covington EL, Fiveash JB, Popple RA. Using a whiteboard web application for tracking treatment workflow metrics for dosimetrists and physicians. *Med Dosim*. 2020;45(1):73-76. doi:10.1016/j.meddos.2019.07.002

5. Kalet AM, Kim M, Hendrickson KRG, et al. Automated planning stage tracking and analysis through an integrated whiteboard system. *Physica Medica*. 2022;101:62-70. doi:10.1016/j.ejmp.2022.08.003

6. Wu B, Ricchetti F, Sanguineti G, et al. Patient geometry-driven information retrieval for IMRT treatment plan quality control. *Med Phys*. 2009;36(12):5497-5505. doi:10.1118/1.3253464

7. Appenzoller LM, Michalski JM, Thorstad WL, Mutic S, Moore KL. Predicting dose-volume histograms for organs-at-risk in IMRT planning. *Medical Physics*. 2012;39(12):7446-7461. doi:10.1118/1.4761864

8. Yuan L, Ge Y, Lee WR, Yin FF, Kirkpatrick JP, Wu QJ. Quantitative analysis of the factors which affect the interpatient organ-at-risk dose sparing variation in IMRT plans. *Medical Physics*. 2012;39(11):6868-6878. doi:10.1118/1.4757927

9. Foy JJ, Marsh R, Ten Haken RK, et al. An analysis of knowledge-based planning for stereotactic body radiation therapy of the spine. *Pract Radiat Oncol*. 2017;7(5):e355-e360. doi:10.1016/j.prro.2017.02.007

10. Panettieri V, Ball D, Chapman A, et al. Development of a multicentre automated model to reduce planning variability in radiotherapy of prostate cancer. *Phys Imaging Radiat Oncol*. 2019;11:34-40. doi:10.1016/j.phro.2019.07.005

11. Costa E, Richir T, Robilliard M, et al. Assessment of a conventional volumetric-modulated arc therapy knowledge-based planning model applied to the new Halcyon© O-ring linac in locoregional breast cancer radiotherapy. *Phys Med*. 2021;86:32-43. doi:10.1016/j.ejmp.2021.05.022

12. Rusu I, Roeske J, Solanki A, Kang H. Fully automated planning and delivery of hippocampal-sparing whole brain irradiation. *Med Dosim*. 2022;47(1):8-13. doi:10.1016/j.meddos.2021.06.004

13. Barragan-Montero AM, Nguyen D, Lu W, et al. Three-dimensional dose prediction for lung IMRT patients with deep neural networks: robust learning from heterogeneous beam configurations. *Med Phys*. 2019;46(8):3679-3691. doi:10.1002/mp.13597

14. Nguyen D, Jia X, Sher D, et al. 3D radiotherapy dose prediction on head and neck cancer patients with a hierarchically densely connected U-net deep learning architecture. *Phys Med Biol*. 2019;64(6):065020. doi:10.1088/1361-6560/ab039b

15. Nguyen D, Long T, Jia X, et al. A feasibility study for predicting optimal radiation therapy dose distributions of prostate cancer patients from patient anatomy using deep learning. *Sci Rep*. 2019;9(1):1076. doi:10.1038/s41598-018-37741-x

16. Kaderka R, Mundt RC, Li N, et al. Automated Closed- and Open-Loop Validation of Knowledge-Based Planning Routines Across Multiple Disease Sites. *Pract Radiat Oncol*. 2019;9(4):257-265. doi:10.1016/j.prro.2019.02.010

17. Hirashima H, Nakamura M, Mukumoto N, et al. Reducing variability among treatment machines using knowledge-based planning for head and neck, pancreatic, and rectal cancer. *J Appl Clin Med Phys*. 2021;22(7):245-254. doi:10.1002/acm2.13316

18. Nguyen D, Barkousaraie AS, Shen C, Jia X, Jiang S. Generating Pareto Optimal Dose Distributions for Radiation Therapy Treatment Planning: 22nd International Conference on Medical Image Computing and Computer-Assisted Intervention, MICCAI 2019. Shen D, Yap PT, Liu T, et al., eds. *Medical Image Computing and Computer Assisted Intervention – MICCAI 2019 - 22nd International Conference, Proceedings*. Published online 2019:59-67. doi:10.1007/978-3-030-32226-7_7

19. Jensen PJ, Zhang J, Koontz BF, Wu QJ. A Novel Machine Learning Model for Dose Prediction in Prostate Volumetric Modulated Arc Therapy Using Output Initialization and Optimization Priorities. *Front Artif Intell*. 2021;4:624038. doi:10.3389/frai.2021.624038

20. Ma J, Bai T, Nguyen D, et al. Individualized 3D Dose Distribution Prediction Using Deep Learning. In: Nguyen D, Xing L, Jiang S, eds. *Artificial Intelligence in Radiation Therapy*. Springer International Publishing; 2019:110-118. doi:10.1007/978-3-030-32486-5_14

21. Ma J, Nguyen D, Bai T, et al. A feasibility study on deep learning-based individualized 3D dose distribution prediction. *Medical Physics*. 2021;48(8):4438-4447. doi:10.1002/mp.15025

22. Gao R, Arberet S, Kraus M, et al. Demo: Generative AI helps Radiotherapy Planning with User Preference. *arXiv*. Preprint posted online December 8, 2025:arXiv:2512.08996. doi:10.48550/arXiv.2512.08996

23. He K, Zhang X, Ren S, Sun J. Deep Residual Learning for Image Recognition. In: 2016:770-778. Accessed February 25, 2026. https://openaccess.thecvf.com/content_cvpr_2016/html/He_Deep_Residual_Learning_CVPR_2016_paper.html

24. Wu Y, He K. Group Normalization. In: 2018:3-19. Accessed February 25, 2026. https://openaccess.thecvf.com/content_ECCV_2018/html/Yuxin_Wu_Group_Normalization_ECCV_2018_paper.html

25. Boureau YL, Ponce J, LeCun Y. A Theoretical Analysis of Feature Pooling in Visual Recognition. In: 2010. Accessed June 8, 2026. https://www.semanticscholar.org/paper/A-Theoretical-Analysis-of-Feature-Pooling-in-Visual-Boureau-Ponce/405aed4b8ecdd869b2e83095dde51c396334115f

26. Shi Z, Ye Y, Wu Y. Rank-based pooling for deep convolutional neural networks. *Neural Networks*. 2016;83:21-31. doi:10.1016/j.neunet.2016.07.003

27. Özdemir C. Avg-topk: A new pooling method for convolutional neural networks. *Expert Systems with Applications*. 2023;223:119892. doi:10.1016/j.eswa.2023.119892

28. Lu W. A non-voxel-based broad-beam (NVBB) framework for IMRT treatment planning. *Phys Med Biol*. 2010;55(23):7175-7210. doi:10.1088/0031-9155/55/23/002

29. Minka T. Divergence measures and message passing. *Microsoft Research Technical Report MSR-TR-2005-173*. Published online 2005. Accessed June 8, 2026. https://miat.inrae.fr/AIGM/biblios/TR-2005-173.pdf

30. Zhang R. Making Convolutional Networks Shift-Invariant Again. *arXiv*. Preprint posted online June 9, 2019:arXiv:1904.11486. doi:10.48550/arXiv.1904.11486

31. Jensen PJ, Zhang J, Wu QJ. Technical note: Interpolated Pareto surface similarity metrics for multi-criteria optimization in radiation therapy. *Medical Physics*. 2020;47(12):6450-6457. doi:10.1002/mp.14541

32. Carol MP. Peacock™: A system for planning and rotational delivery of intensity-modulated fields. *International Journal of Imaging Systems and Technology*. 1995;6(1):56-61. doi:10.1002/ima.1850060108

33. Saw CB, Ayyangar KM, Thompson RB, Zhen W, Enke CA. Commissioning of Peacock System for intensity-modulated radiation therapy. *Med Dosim*. 2001;26(1):55-64. doi:10.1016/s0958-3947(00)00056-x

34. Mackie TR, Balog J, Ruchala K, et al. Tomotherapy. *Semin Radiat Oncol*. 1999;9(1):108-117. doi:10.1016/s1053-4296(99)80058-7

35. Langen KM, Papanikolaou N, Balog J, et al. QA for helical tomotherapy: Report of the AAPM Task Group 148. *Medical Physics*. 2010;37(9):4817-4853. doi:10.1118/1.3462971